\documentclass{ieeeaccess}
\usepackage{cite}
\usepackage{amsmath,amssymb,amsfonts}
\usepackage{algorithmic}
\usepackage{graphicx}
\usepackage{textcomp}
\usepackage{gensymb}

\def\BibTeX{{\rm B\kern-.05em{\sc i\kern-.025em b}\kern-.08em
    T\kern-.1667em\lower.7ex\hbox{E}\kern-.125emX}}
\begin{document}
\history{Date of publication xxxx 00, 0000, date of current version xxxx 00, 0000.}
\doi{10.1109/ACCESS.2017.DOI}
\newlength{\xfigwd}
\setlength{\xfigwd}{\columnwidth}

\title{Yagi-UHF/VHF Phased Array Catalog Radiative Analysis}

\author{\IEEEauthorblockN{LUIS M., BRES\IEEEauthorrefmark{1},
LUIS A., HERNANDEZ\IEEEauthorrefmark{2}, RICARDO C., LEDEZMA\IEEEauthorrefmark{3}, and
TEVIET D., CREIGHTON\IEEEauthorrefmark{4}}\\
\IEEEauthorblockA{\normalfont{South Texas Space Science Institute, University of Texas Rio Grande Valley, TX 78520 USA}\\
Email: \IEEEauthorrefmark{1}luismario.brescastro01@utrgv.edu,
\IEEEauthorrefmark{2}luis.hernandez16@utrgv.edu,
\IEEEauthorrefmark{3}ricardo.castillo03@utrgv.edu,
\IEEEauthorrefmark{4}teviet.creighton@utrgv.edu}}

\tfootnote{This project was supported by funding from the University of Texas Rio Grande Valley.}

\markboth
{Author \headeretal: Preparation of Papers for IEEE TRANSACTIONS and JOURNALS}
{Author \headeretal: Preparation of Papers for IEEE TRANSACTIONS and JOURNALS}

\corresp{Corresponding author: Luis M. Bres (e-mail: luis.bres95@gmail.com).}

\begin{abstract}
Phased arrays used for satellite communications typically use patch antenna uniform panel arrays~\cite{9515267}. To achieve side lobe reduction, the industry conventionally uses large element arrays~\cite{chen2022} at the expense of elevated costs for their back-end systems. The phased array literature generally uses a single elevation plane beam pattern cut to assess side lobe reduction. Here, we report the analysis of side lobe reduction over elevation and azimuth.
We perform this analysis for a catalog of array configurations, analyzing their radiative domain features with an eye toward satellite communication. The setup consists of 20 pairs of dual-polarized Yagi-UHF/VHF antennas. The array catalog will include: uniform, linear, cross-linear, Y-shaped, ringed, and random arrays. This comprehensive theoretical analysis consists of four sections: general analysis of side lobe behavior, antenna element number analysis, electronic steering analysis, electro-mechanical beam steering analysis, and array density analysis. In this paper, we showed that whereas there are outlier layouts that over perform in some circumstances, random arrays are superior in most metrics.

\end{abstract}


\titlepgskip=-15pt

\maketitle

\section{Introduction}
\label{sec:introduction}
\PARstart{P}{hased} arrays manipulate signal amplitudes and phases to enhance the main lobe ($\mathbf{ML}$), reduce side lobes ($\mathbf{SL}$), enable electronic steering, improve signal-to-noise ratio, and support multiple links~\cite{balanis}. 
Zhang, Jian et al.~\cite{6238181} worked on a Yagi-Uda patch antenna linear phased array with $-7$\,dBi $\mathbf{SL}$ attenuation. Saharani et al.~\cite{10867556} worked on a 139-element uniform array that achieved a 72\,dBi gain, a 1° beam width, and a $\mathbf{SL}$ of 25.37\,dBi. Pan Wu et al.~\cite{WU2024100276} evaluate several array layouts: a random array with $-30$\,dB $\mathbf{SL}$ attenuation, and a uniform array with $-20$\,dB $\mathbf{SL}$ attenuation.
All of these papers evaluate the E($\theta$)-plane (elevation) $\mathbf{SL}$ levels for a single H($\phi$)-plane (azimuth) angle, neglecting the variation of the beam pattern over the H($\phi$)-plane.
Ahmed, Fayyadh H. et al.~\cite{s25123714} worked on beam steering phased array antennas, where they evaluated E($\theta$)-plane beam steering with different phase shifts. Saha et al.~\cite{10238083} show the steering range of a microstrip planar-phased-array. Their scope of results is limited as they only evaluate a few beam steering angles. 
Pan Wu et al.~\cite{WU2024100276} achieved $-40$\,dB $\mathbf{SL}$ attenuation for clustered arrays. Wan, Yinglu et al.~\cite{10850628} evaluated a 1x16-element phased array with $0.5\lambda$ and $1\lambda$ element spacings, showing $\mathbf{SL}$ levels increase as the spacing increases. They also performed an element sweep analysis (i.e.\ varying the number of elements), showing the increase in the $\mathbf{ML}$ with increasing elements. These papers showed a some E($\theta$)-plane cuts at distinct H($\phi$)-plane angles.

This study builds on our previous work: the radiation/spectral performance of random/uniform Yagi-UHF/VHF phased arrays were analyzed, demonstrating improved $\mathbf{SL}$ attenuation for random layouts, and a safe minimum spacing ($\lambda_{UHF}=0.68$\,m and $\lambda_{VHF}=2.06$\,m) between the antennas; studies on element variation, electronic beam steering, and array density effects were conducted~\cite{11533406}; and astronomical studies with the Low Frequency All Sky Monitor (LoFASM)~\cite{LOFASM3}, a group of phased array stations established across the USA to monitor the sky for low-frequency transient phenomena. In this study, we expanded the analysis to a catalog of phased array sets.

\begin{figure}[t!]
\centering
\begin{minipage}{0.48\columnwidth}
    \centering
    \includegraphics[width=\columnwidth,clip=true]{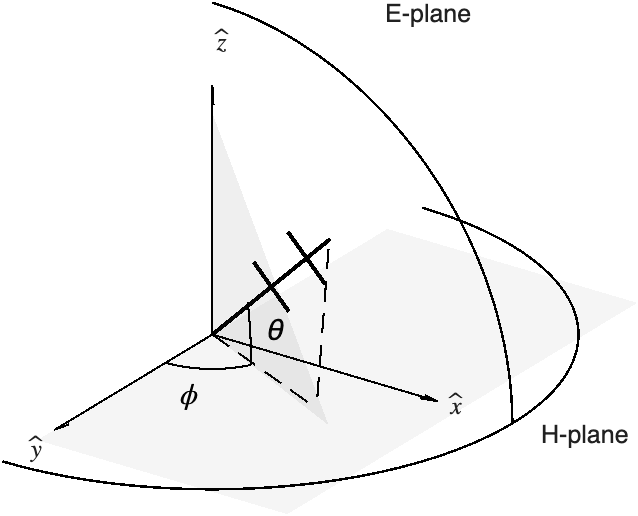}
    \small a) Antenna axis framework.
\end{minipage}\hfill
\begin{minipage}{0.48\columnwidth}
    \centering
    \includegraphics[width=\columnwidth,clip=true]{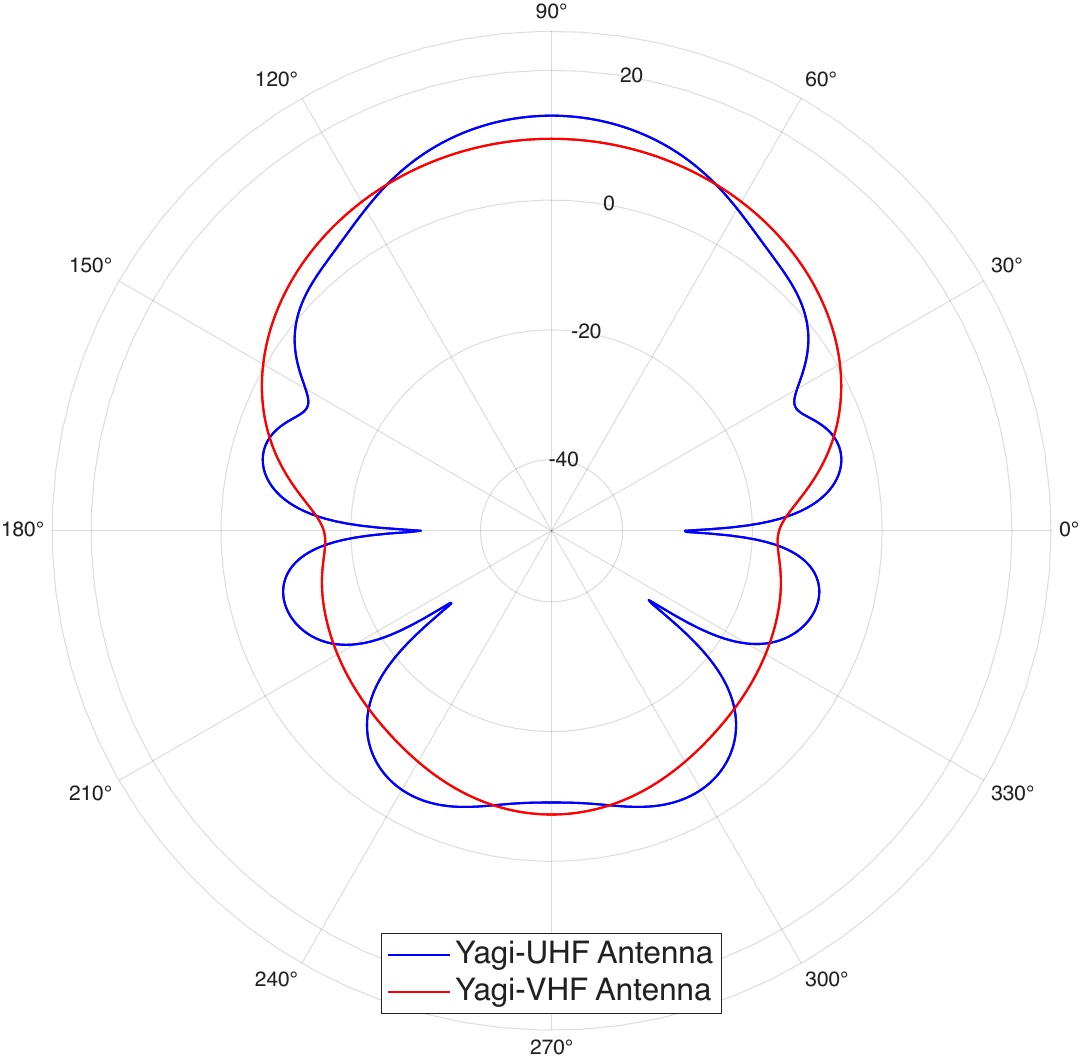}
    \small b) Yagi-UHF/VHF beam pattern.
\end{minipage}
\caption{Illustration of coordinate system and beam pattern.}
\label{AxisFig}
\end{figure}

\section{Metrics}

\textbf{Axes}
The electric polarization is aligned with the elevation plane (E($\theta$)-plane), and the magnetic polarization is aligned with the azimuthal plane (H($\phi$)-plane). The antennas are arranged in a horizontal plane, with $\theta=90^\circ$ representing the zenith direction normal to that plane. Fig.~\ref{AxisFig} shows the antenna's axis framework, where we define the $\theta$ and $\phi$ angles of rotation for the E($\theta$)-plane and H($\phi$)-plane respectively.

\textbf{Beam Pattern [dBi]}
The beam pattern is the radiation emitted from the antenna as a function of space coordinates and frequency,  indicating its sensitivity to received and transmitted signals. A non-resonant-frequency beam pattern is less efficient than a resonant frequency beam pattern.

\begin{figure}[t!]
    \centering
    \begin{minipage}[t]{0.4\columnwidth}
        \centering
        \includegraphics[height=0.17\textheight,clip=true]{figures/YagiUV_single.pdf}
        
    \end{minipage}\hfil
    \begin{minipage}[t]{0.4\columnwidth}
        \centering
        \includegraphics[height=0.17\textheight,clip=true]{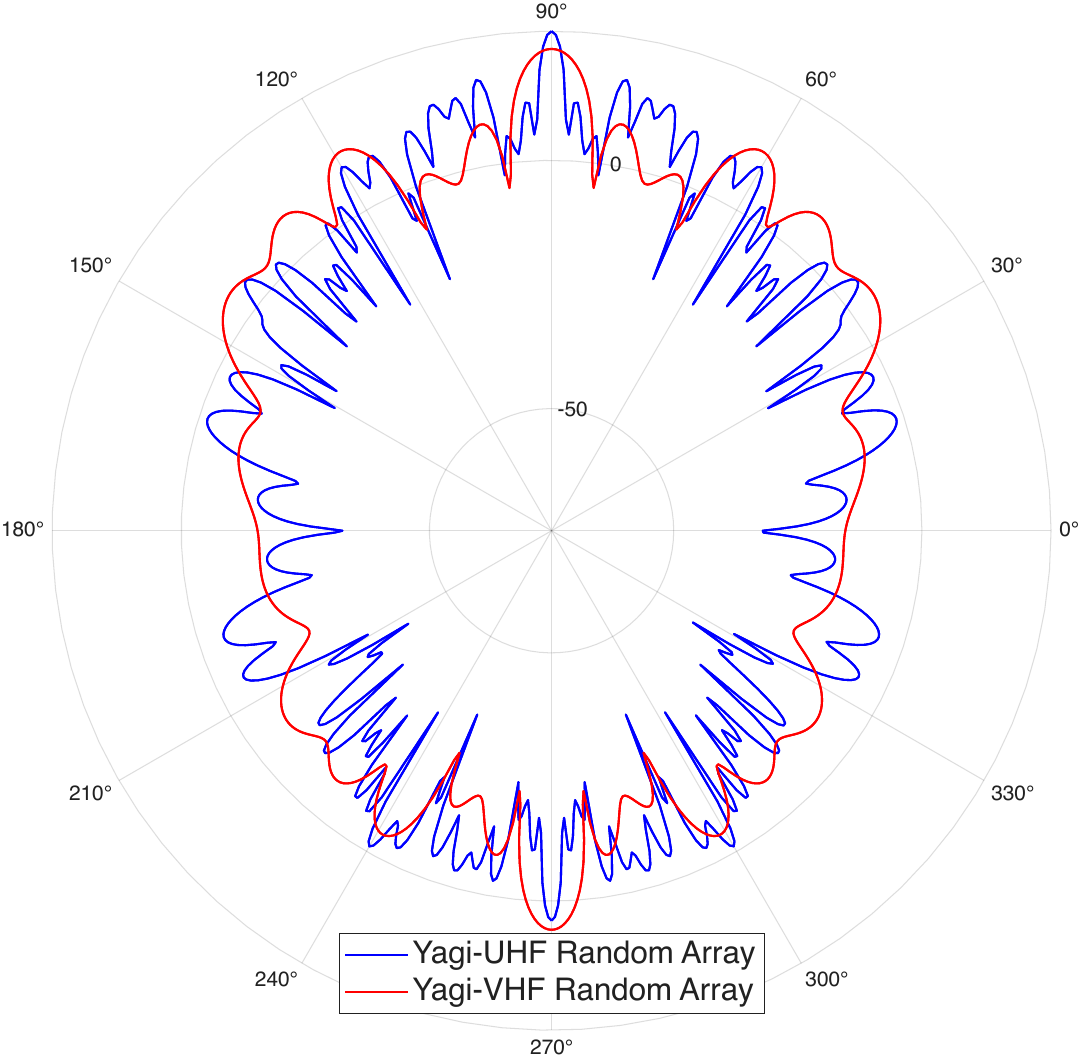}
        
    \end{minipage}

    \caption{E($\theta$)-plane beam pattern for a single and a 20-element random phased array of Yagi-UHF/VHF antennas.}
    \label{UHFbp1v20}
\end{figure}

Using the same antennas as in~\cite{11533406}, the Yagi-UHF beam pattern ($f_r=435$ MHz) has a $\mathbf{ML}$ of 13\,dBi. Fig.~\ref{UHFbp1v20}a shows a sharper beam pattern. The Yagi-VHF beam pattern ($f_r=145$ MHz) has an $\mathbf{ML}$ of 9.44\,dBi. Fig.~\ref{UHFbp1v20}a shows a broader beam pattern.

The beam pattern of a phased array is proportional to the product of the array factor and the beam pattern of an individual antenna~\cite{mailloux2005}. The array factor is a complex-value matrix that represents the amplitude and phase of the signal in the array elements for a given direction.

\begin{equation}
AF_{\phi,\theta}=\sum_{n=1}^{N}A_ne^{i\left(\vec{k}(\phi,\theta)-\vec k_s\right)\cdot \vec r_n}\label{AF}
\end{equation}

The $\phi$ and $\theta$ subscripts represent the spherical angles of the incoming wave (the variables we will scan over), and $\vec{k}(\phi,\theta)$ is its wave vector. The steering wave vector $\vec k_s$ is the ``pointing'' direction of the array, determining the phase shifts applied to the antenna signals to electronically steer the beam. The combination $w_n=A_ne^{-i\vec k_s\cdot \vec r_n}$ is the complex weight of the antenna element, which includes amplitude ($A_n$) and phase shift. 
The final phased array beam pattern $F(\phi,\theta)$ is the square of the array factor's magnitude, normalized by the maximum array factor magnitude, and multiplied by the antenna individual pattern in linear scale $P_\mathrm{ant,lin}(\phi,\theta)=10^{P_\mathrm{ant,dBi}/10}$ and converted back to dBi scale~\cite{johnson1993}.

\begin{equation}
F(\phi,\theta)_\mathrm{dBi} = 10 \log_{10} \left( P_\mathrm{ant,lin}(\phi,\theta) \frac{\lvert AF_{\phi,\theta} \rvert^2}{\lvert AF_{\phi,\theta} \rvert_\mathrm{max}} \right)
\end{equation}

\begin{figure}[b!]
\centering
\begin{minipage}{0.48\columnwidth}
    \centering
    \includegraphics[width=\columnwidth,clip=true]{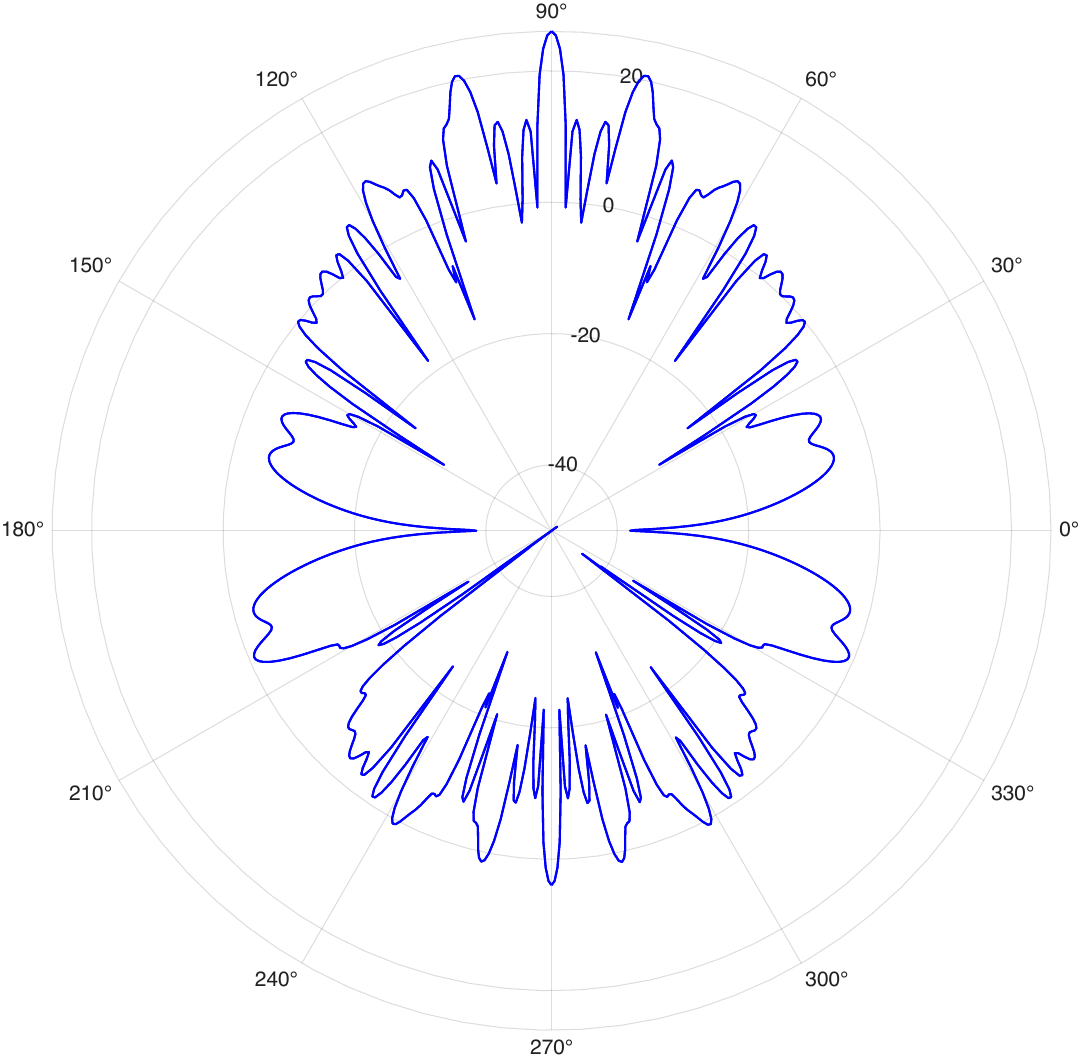}
    
\end{minipage}\hfill
\begin{minipage}{0.48\columnwidth}
    \centering
    \includegraphics[width=\columnwidth,clip=true]{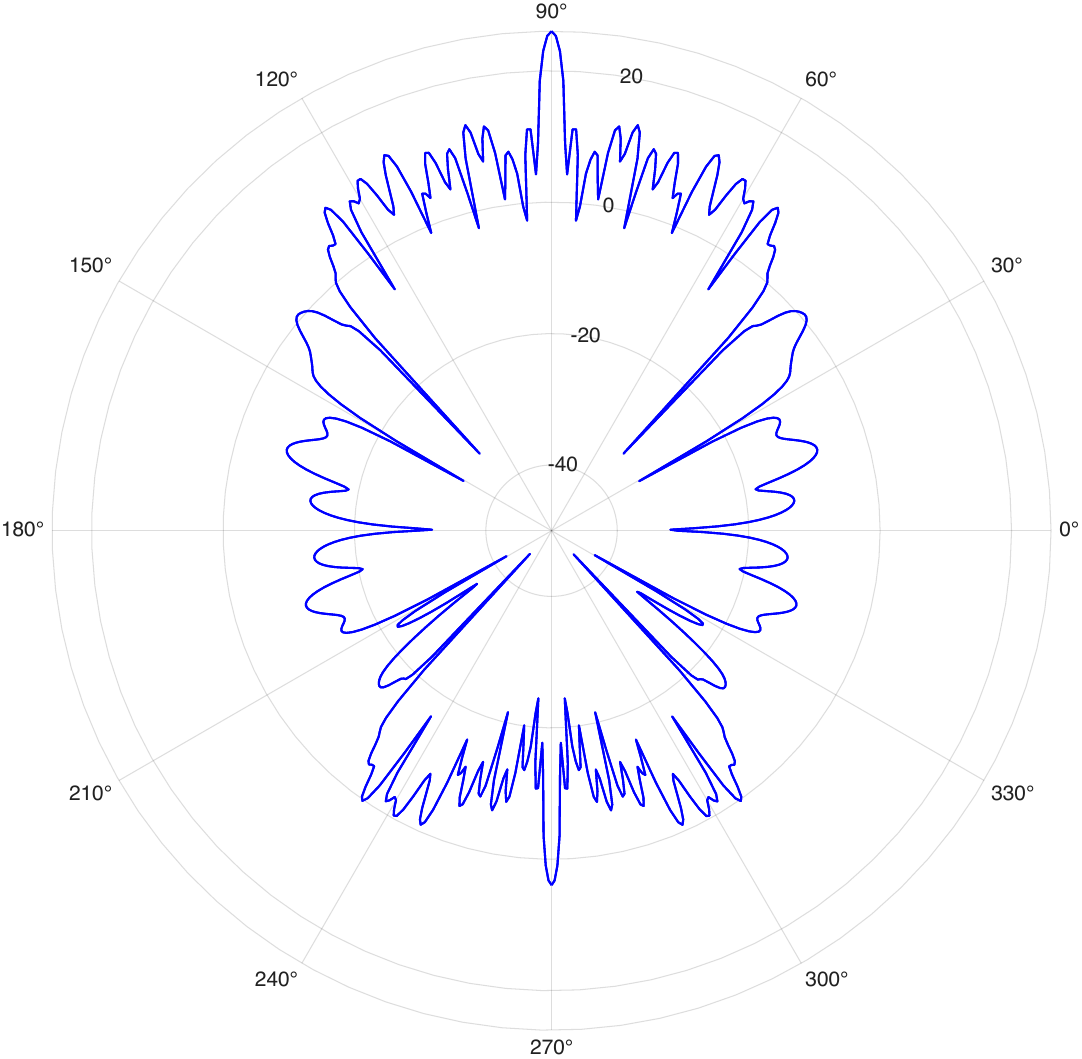}
\end{minipage}
\caption{Yagi-UHF random array E($\theta$)-plane beam pattern at $-98^\circ$ and $-16^\circ$ H($\phi$)-plane angles, illustrating how $\mathbf{SL}$ patterns can vary significantly with different H($\phi$)-plane angles.}
\label{bpslices2D}
\end{figure}

\textbf{Beam pattern metrics}
The $\mathbf{ML}$ (dBi) of a beam pattern is the region where the beam pattern has its highest intensity, characterized by an overall magnitude, beam width, and direction; whereas the $\mathbf{SL}$ is the next peak intensity region~\cite{antennaTheory}. To maximize the signal and minimize noise or interference, we want a narrow, maximized $\mathbf{ML}$ beam and an attenuated $\mathbf{SL}$.
Many beam pattern analyses consider only a single E($\theta$)-plane slice, but we would like to consider more robust metrics of the full $(\theta,\phi)$ beam pattern: as shown in Fig.~\ref{bpslices2D}, the strength and position of side lobes for a given E($\theta$)-plane slice may depend strongly on the H($\phi$)-plane angle along which the slice is taken. We define the side lobe angular magnitude $\mathbf{SL(\phi)}$ (dBi) as the peak $\mathbf{SL}$ value of an E($\theta$)-plane beam pattern at any given H($\phi$)-plane angle.
We also note the half-power beam width $\mathbf{BW_{HP}}$ ($\degree$), which is the angular E($\theta$)-plane beam width of the half-power of the main lobe ($\mathbf{ML_{HP}}$); this is less sensitive to the particular choice of $\phi$.

The Main Lobe-to-Clutter $\mathbf{MLC}$ ratio (dB, similar to directivity) is the pattern's $\mathbf{ML}$ value divided by the beam pattern average, $\mathbf{\langle BP \rangle}$. Conceptually, this represents the array's ability to select a target point emitter from an isotropic noisy background; equivalently, it is the expectation (mean) level of interference from another comparable point emitter assuming the interferer is equally likely to lie in any direction.
This metric is in dB, i.e.\ the log of the ratio between $\mathbf{ML}$ and $\mathbf{\langle BP \rangle}$. The total solid angle of the rectangular region $R$ in spherical coordinates is $\Omega_{BP} = \int_{\Omega_{BP}} d\Omega = \int_{\phi_1}^{\phi_2} \int_{\theta_1}^{\theta_2} \cos\theta \, d\theta \, d\phi$
\begin{equation}
MLC = \frac{ B_{peak}}{ \langle B \rangle_{\Omega_{\text{BP}}} }
= \frac{
\displaystyle B_{peak}(\theta_{ML}, \phi_{ML})
}{
\displaystyle \frac{1}{\Omega_{\text{BP}}} \int_{\Omega_{\text{BP}}} B(\theta, \phi)\, d\Omega
}
\end{equation}

\begin{figure}[b!]
    \centering

    \begin{minipage}{0.48\columnwidth}
        \centering
        \includegraphics[width=\columnwidth,clip=true]{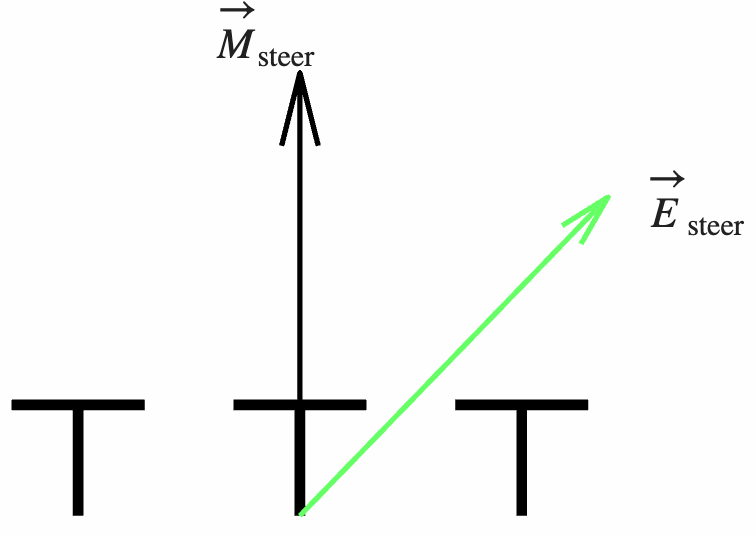}
        
    \end{minipage}
    \hfill
    \begin{minipage}{0.48\columnwidth}
        \centering
        \includegraphics[width=\columnwidth,clip=true]{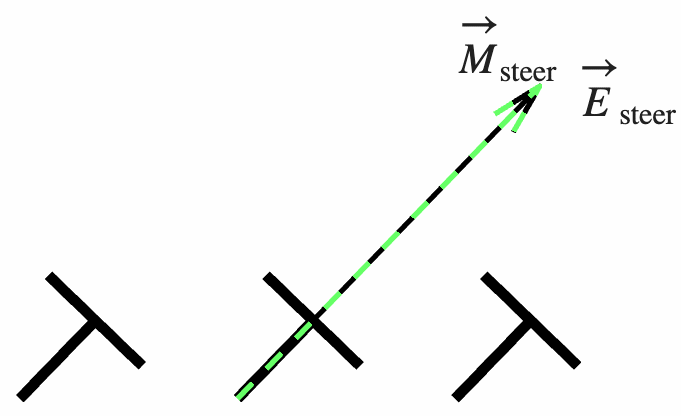}
        
    \end{minipage}


    \begin{minipage}{0.48\columnwidth}
        \centering
        \includegraphics[width=\columnwidth,clip=true]{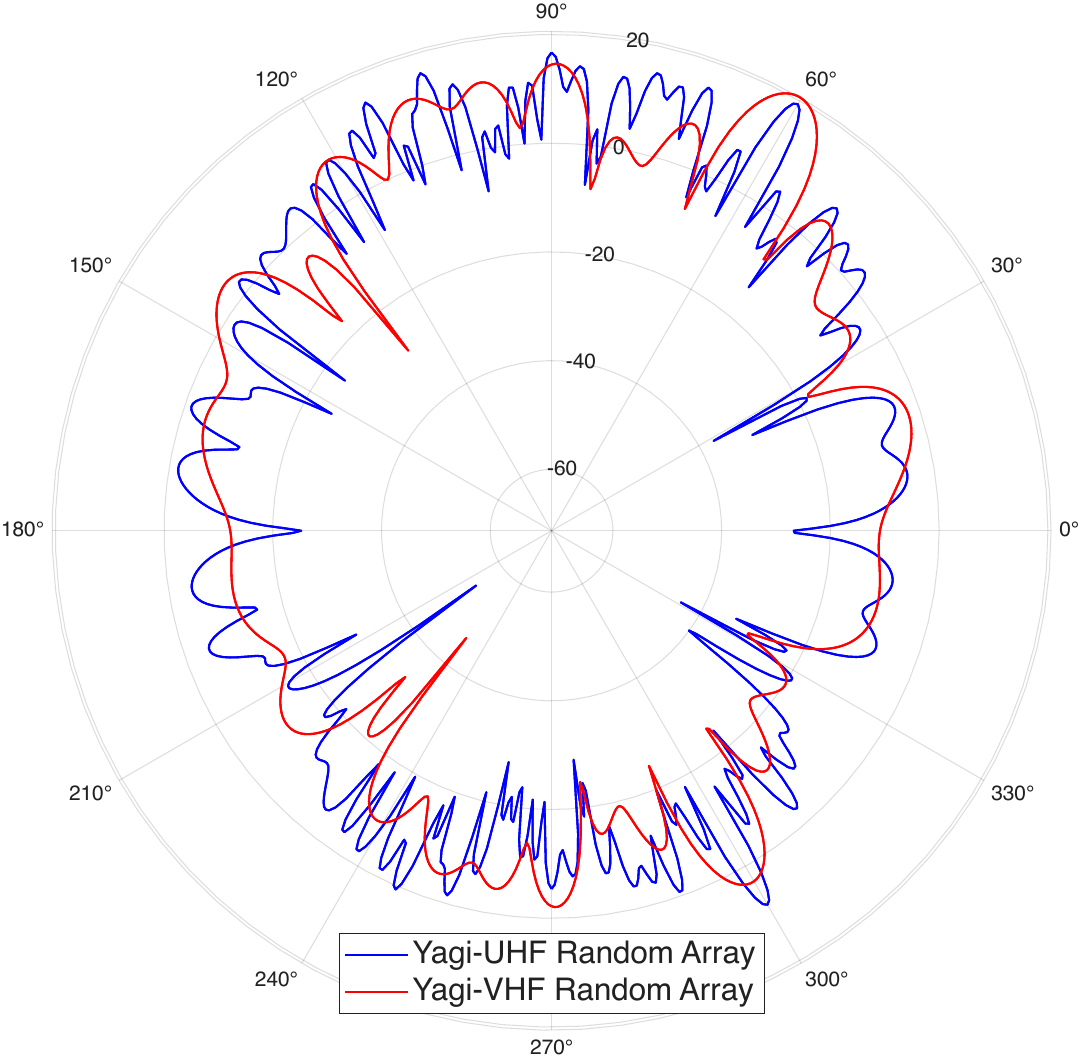}
        
    \end{minipage}
    \hfill
    \begin{minipage}{0.48\columnwidth}
        \centering
        \includegraphics[width=\columnwidth,clip=true]{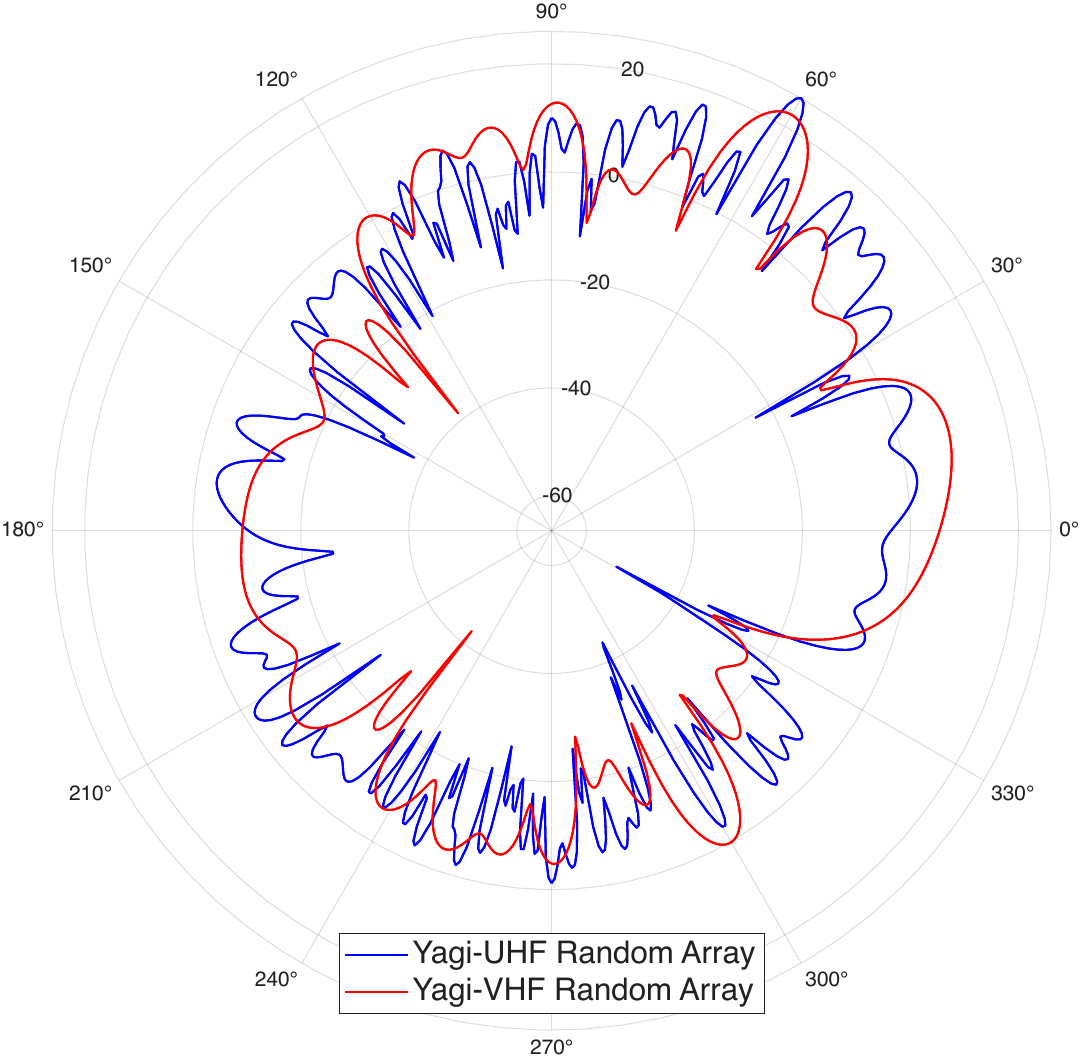}
        
    \end{minipage}

    \caption{Demonstration of beam-steering techniques. Top/bottom-left: $60\degree$ electronic steering. Top/bottom-right: $60\degree$ electronic-mechanical steering.}
    \label{EandEMdemo}
\end{figure}

\section{Methods}

\textbf{General Analysis}
We analyzed a 20-element, 3\,m spaced ($4.35\lambda_{UHF}$ and $1.45\lambda_{VHF}$) Yagi-UHF/VHF phased array catalog's H($\phi$)-plane $\mathbf{SL(\phi)}$ behavior. Fig.~\ref{bpslices2D} shows how different H($\phi$)-plane slices can differ in $\mathbf{SL}$ patterns; section~\ref{s:general-analysis} gives a systematic analysis.

\textbf{Antenna Element Sweep Analysis}
A 3\,m spaced ($4.35\lambda_{UHF}$ and $1.45\lambda_{VHF}$), Yagi-UHF/VHF phased array catalog element sweep ($1-20$) analysis was performed, evaluating various metrics as a function of the number of elements. Fig.~\ref{UHFbp1v20} shows increasing the number of elements sharpens the beam pattern; section~\ref{s:array-element-sweep-analysis} gives a systematic analysis.

\begin{figure}[t!]
    \centering
    \includegraphics[width=\columnwidth,clip=true]{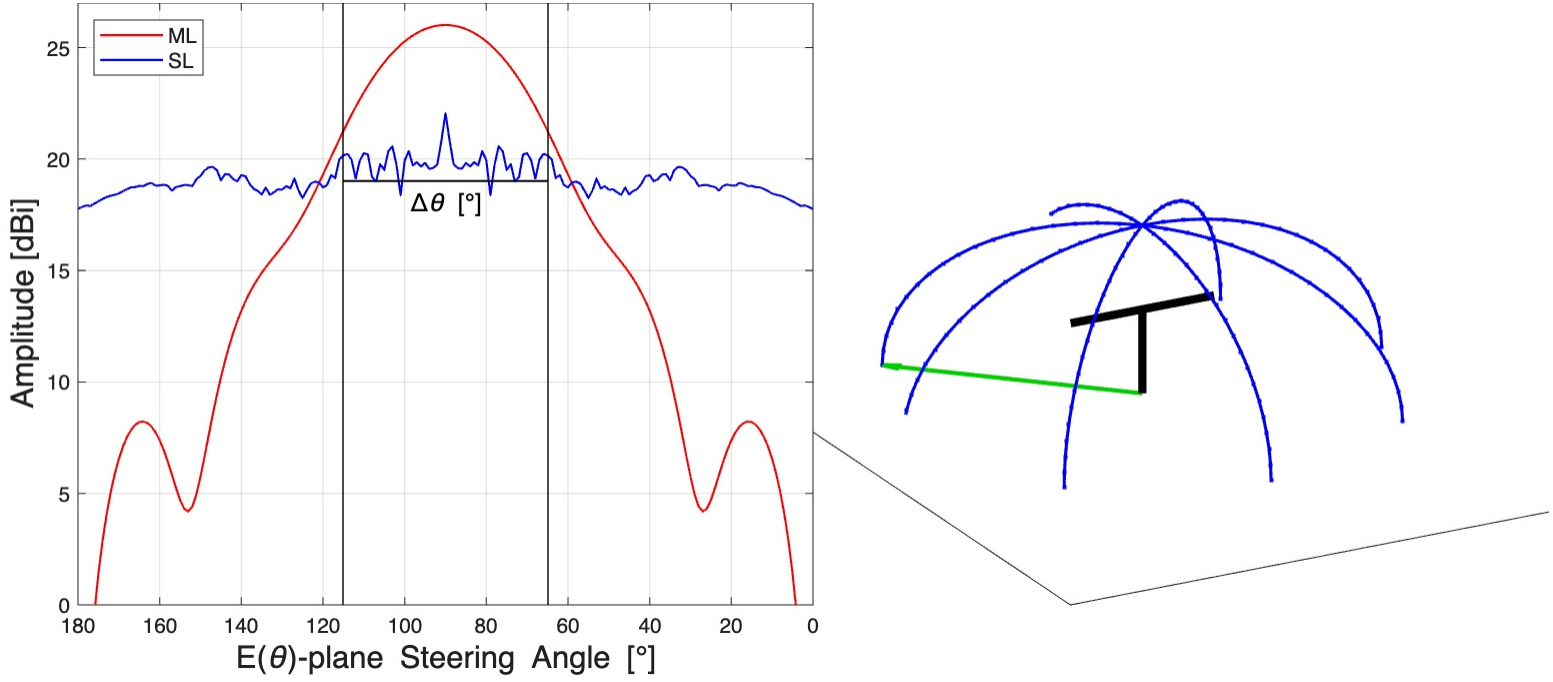}
    \caption{Field of view $\Delta\theta$. Left: $\mathbf{ML}$ and $\mathbf{SL}(\phi)$ electronic E($\theta$)-plane beam tracking. Right: E($\theta$)-plane electronic sweeps in the H($\phi$)-plane.}
    \label{DthetaDemo}
\end{figure}

\textbf{Electronic Steering Analysis}
Next, we consider how the fixed 20-element, 3\,m spaced ($4.35\lambda_{UHF}$ and $1.45\lambda_{VHF}$) array behavior changes for targets off the zenith. The electronic-only analysis assumes that the antennas are mechanically fixed at the zenith, E($\theta$)-plane angle $\theta=90\degree$, with pointing achieved through the electronic steering angle $\vec\lambda_s$ in Equation~(\ref{AF}). The electronic steering sweeps through E($\theta$)-plane angles from $90\degree$--$0\degree$ for H($\phi$)-plane angle $0\degree$. Fig.~\ref{EandEMdemo}a illustrates this electronic-only steering, and section~\ref{E-plane-electronic-steering-analysis} provides a systematic analysis.
We define the field of view $\Delta\theta(\phi)$ as the range in E($\theta$)-plane angle $\theta$ over which the $\mathbf{ML}$ is equal to or higher than the highest $\mathbf{SL(\phi)}$, for a given azimuthal cut $\phi$. Fig.~\ref{DthetaDemo}-right illustrates the E($\theta$)-plane beam steering sweeps for various H($\phi$)-plane angles, and Fig.~\ref{DthetaDemo}-left shows the $\mathbf{ML}$ and $\mathbf{SL}$ variations with steering angle for a particular $\phi$, defining the field of view $\Delta\theta(\phi)$. Section~\ref{E-plane-electronic-steering-analysis} measures this for all $\phi$ angles; ideally, we would prefer an array with consistent behavior over $\phi$ (i.e.\ no pathological directions).

\textbf{Electronic and Mechanical Steering Analysis}
This analysis considers the effect of changing the array steering direction $\vec\lambda_s$ and the physical alignment of the fixed 20-element, 3\,m spaced ($4.35\lambda_{UHF}$ and $1.45\lambda_{VHF}$) Yagi array elements. Both electronic and mechanical E($\theta$)-plane steering angles sweep from $90\degree$--$0\degree$, with  fixed electronic \& mechanical H($\phi$)-plane steering angle $0\degree$. Fig.~\ref{EandEMdemo}b illustrates this electronic and mechanical steering; section~\ref{s:electronic-and-mechanical-steering} provides a systematic analysis.

\begin{figure}[b!]
\centering
\begin{minipage}{0.48\columnwidth}
    \centering
    \includegraphics[width=\columnwidth,clip=true]{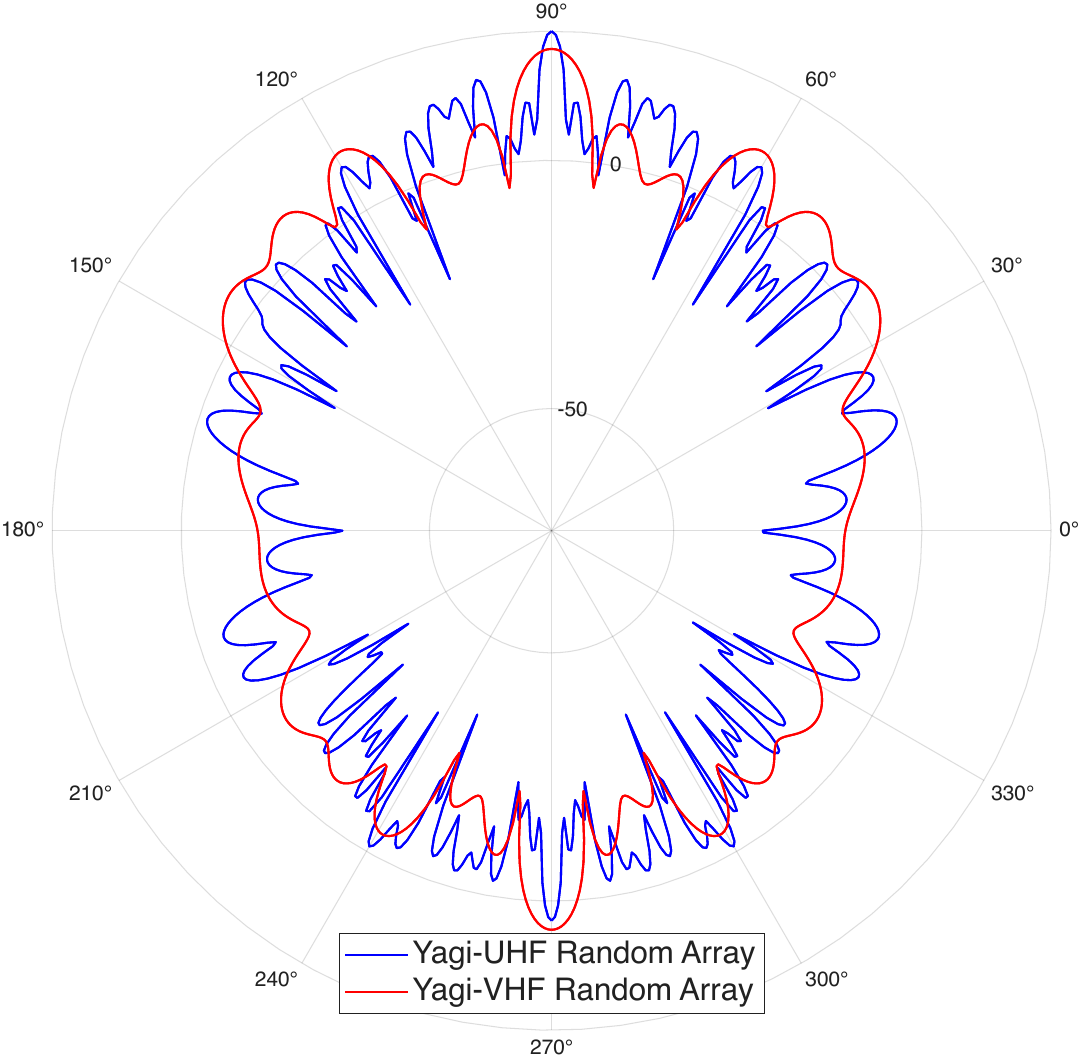}
    
\end{minipage}\hfill
\begin{minipage}{0.48\columnwidth}
    \centering
    \includegraphics[width=\columnwidth,clip=true]{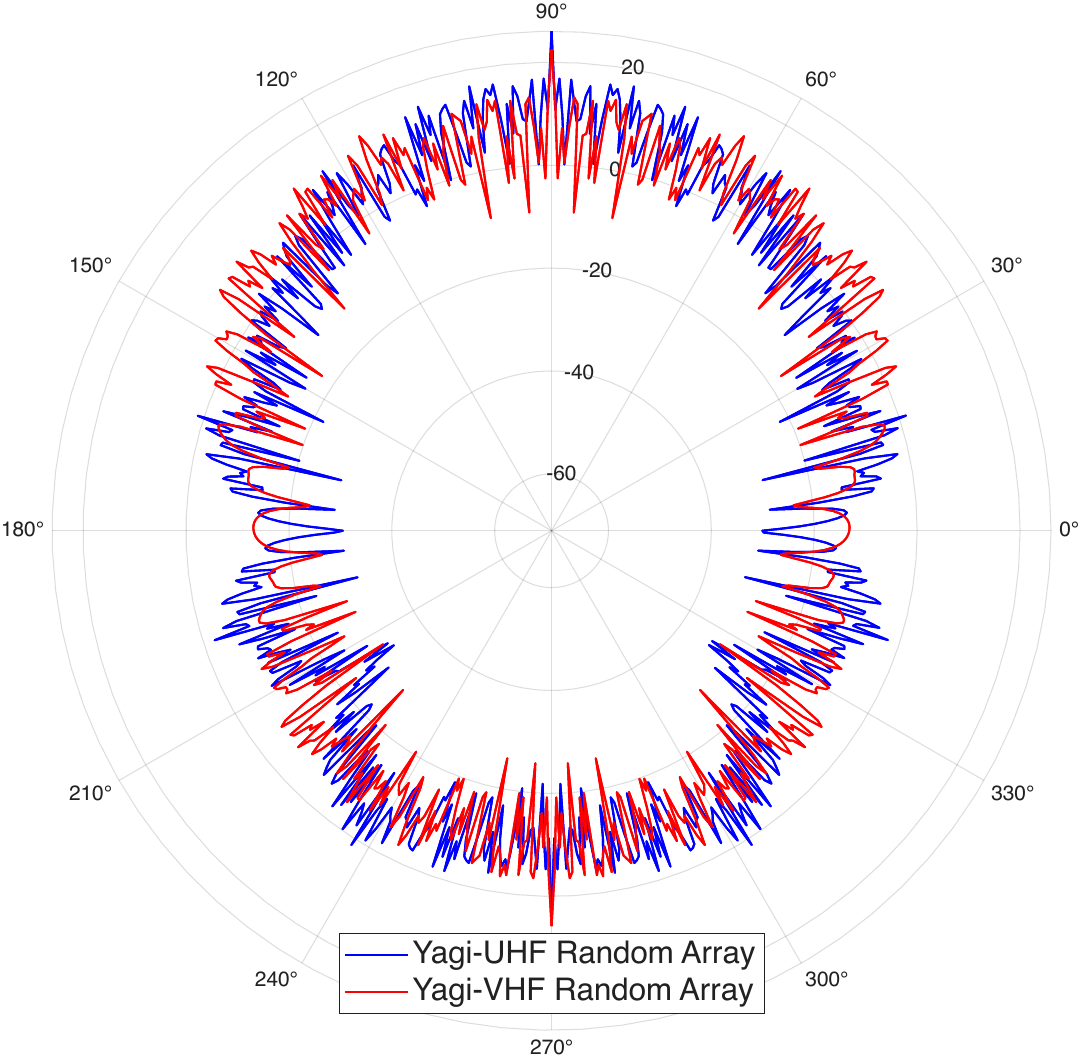}
\end{minipage}
\caption{Yagi-UHF/VHF 20-element random phased array E($\theta$)-plane beam pattern cut | 3\,m and 30\,m spacing}
\label{ABRA}
\end{figure}
\textbf{Array Density Analysis}
Finally, we analyzed inter-element spacing effects for a fixed 20-element Yagi-UHF/VHF phased array catalog. The spacing sweeps from 3\,m -- 30\,m, with a corresponding sweep in array aperture (baseline) radius from 10\,m -- 100\,m.
Fig.~\ref{ABRA} illustrates how the beam pattern changes with element spacing; section~\ref{s:array-density-analysis} provides a systematic analysis.

\begin{figure}[t!]
    \centering
    \includegraphics[width=\columnwidth,clip=true]{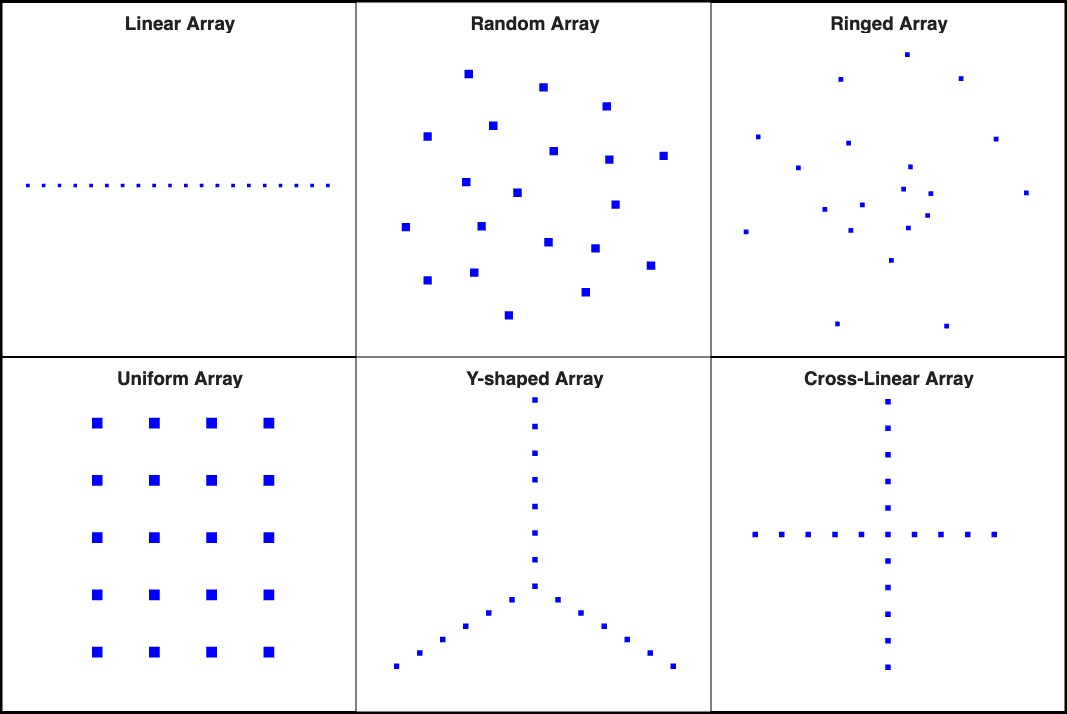}
    \caption{Array catalog for our Yagi-UHF/VHF antennas.}
    \label{Coordinates}
\end{figure}

\begin{figure}[b!]
    \centering
    \includegraphics[width=\columnwidth,clip=true]{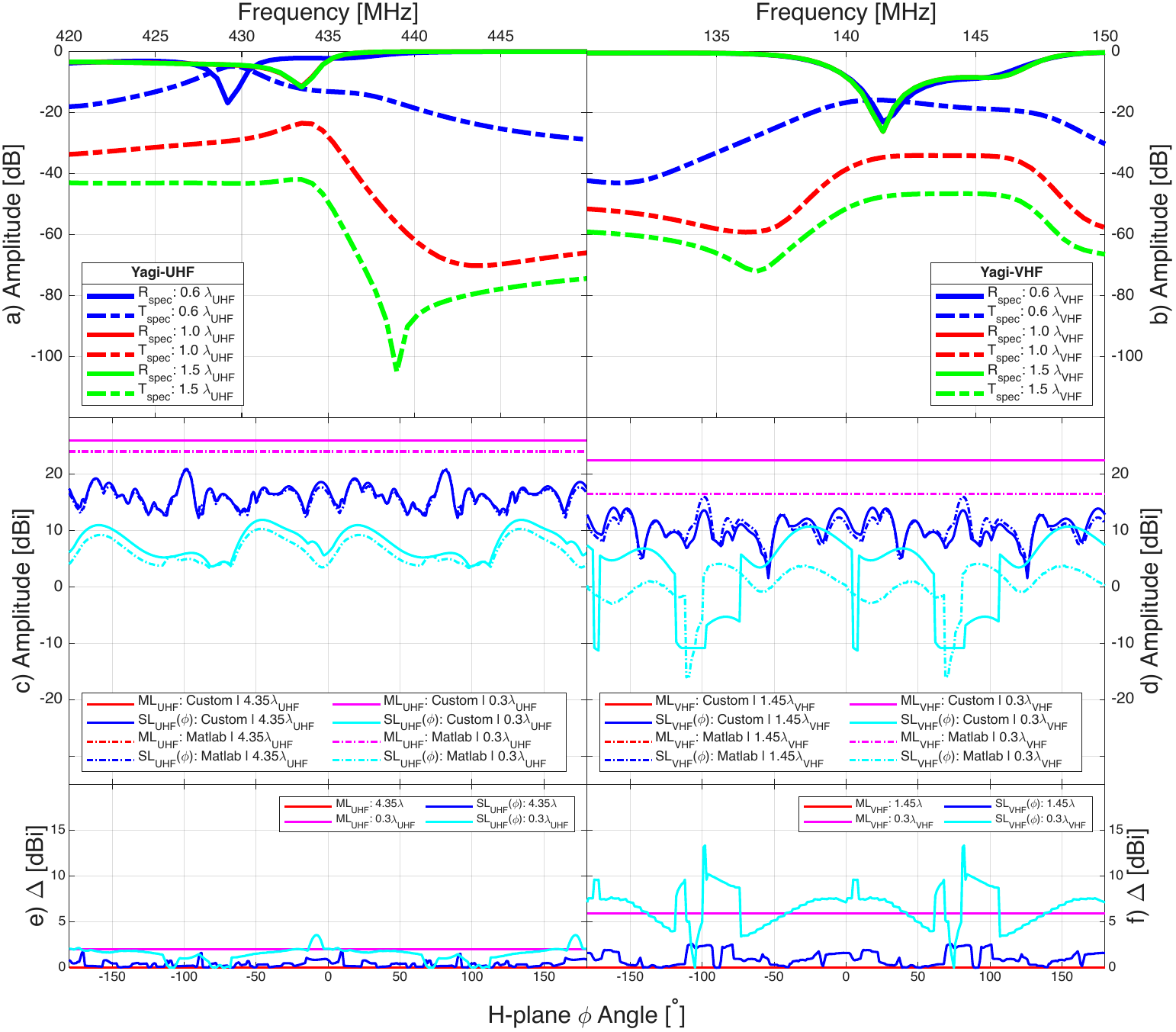}
    \caption{$R_{spec}$-$T_{spec}$ spectra for: a) Yagi-UHF and b) Yagi-VHF. Custom-Matlab model ${SL(\phi)}$ trends for random array: c) Yagi-UHF: 3\,m and $0.3\lambda_\mathrm{UHF}$ spacings, d) Yagi-VHF: 3\,m and $0.3\lambda_\mathrm{VHF}$ spacings. Custom-Matlab model dBi difference on a spacing basis for e) Yagi-UHF and f) Yagi-VHF.}
    \label{SLL_customVmatlab}
\end{figure}
\section{Model Limits}

The equations in Section~II, and used in subsequent sections assume a purely radiative far-field antenna response; this is explained further in~\cite{LuisBres}.  We describe this as our "custom model".  We expect the purely radiative approximation to be adequate for sufficiently sparse antenna arrays; in this section, we quantify this claim by comparing it with commercial antenna simulation packages.

The MATLAB Antenna Toolbox~\cite{mathworks_pattern_function} is a software tool used to simulate antenna structures. It allows radiation pattern visualization and evaluates antenna parameters such as gain and impedance at different frequencies. It calculates S-parameters to evaluate antenna impedance matching, resonant frequency, and bandwidth. Its simulations are generally fast for simple antenna designs, whereas for more complex designs, it is less effective and takes more time.

CST Studio Suite~\cite{cst2024} is an electromagnetic simulation software used for designing and analyzing antennas. It provides full-wave electromagnetic simulations for the radiation pattern, and it provides detailed and accurate S-parameter analysis, allowing the evaluation of impedance matching, resonant frequencies, and bandwidth. Its full-wave electromagnetic solvers offer high accuracy, even for complex antenna structures, and better computational efficiency.

Our model computes a 3D phased-array beam pattern in 1.2\,s on a mid-end workstation, compared to 15.7\,s using MATLAB, allowing deeper analysis; however, it neglects near-field effects modeled by MATLAB and CST.  One way to quantify these effects is to measure the cross-talk between array elements.  Fig.~\ref{SLL_customVmatlab}a and.~\ref{SLL_customVmatlab}b show the reception ($R_{spec}=S_{nn}$) and transmission ($T_{spec}=S_{nm}$) spectra for a 2-element Yagi-UHF/VHF set~\cite{11533406} at different spacings, computed with the MATLAB toolbox. We observed spectral cross-talk ($R_{spec}\cap T_{spec}$) at $<0.6\lambda_{UHF}$ and $<0.8\lambda_{VHF}$ spacings.
The minimum spacing when there is no spectral cross-talk between elements ($R_{spec}>T_{spec}$ for all $f$) can be defined as the far-field limit for our model.

Fig.~\ref{SLL_customVmatlab}c and~\ref{SLL_customVmatlab}d compare the $\mathbf{SL(\phi)}$ computed from our custom model and MATLAB, using a random array with different average element spacings: $4.35\lambda_\mathrm{UHF}$ (3\,m, the target spacing of our test array), $1.45\lambda_\mathrm{VHF}$ (3\,m again), and $0.3\lambda_\mathrm{UHF/VHF}$ (for a near-field comparison).
We see that for our 3\,m target spacing, the purely-radiative approximation performs quite well, whereas for small spacings, where there is transmission cross-talk, our custom model fails, and we observe large pattern differences in $\mathbf{ML}$ and $\mathbf{SL}$. Fig.~\ref{SLL_customVmatlab}e and~\ref{SLL_customVmatlab}f highlight this by showing the dBi difference between the custom and MATLAB models.

\begin{figure}[t!]
    \centering
    \includegraphics[width=\columnwidth,clip=true]{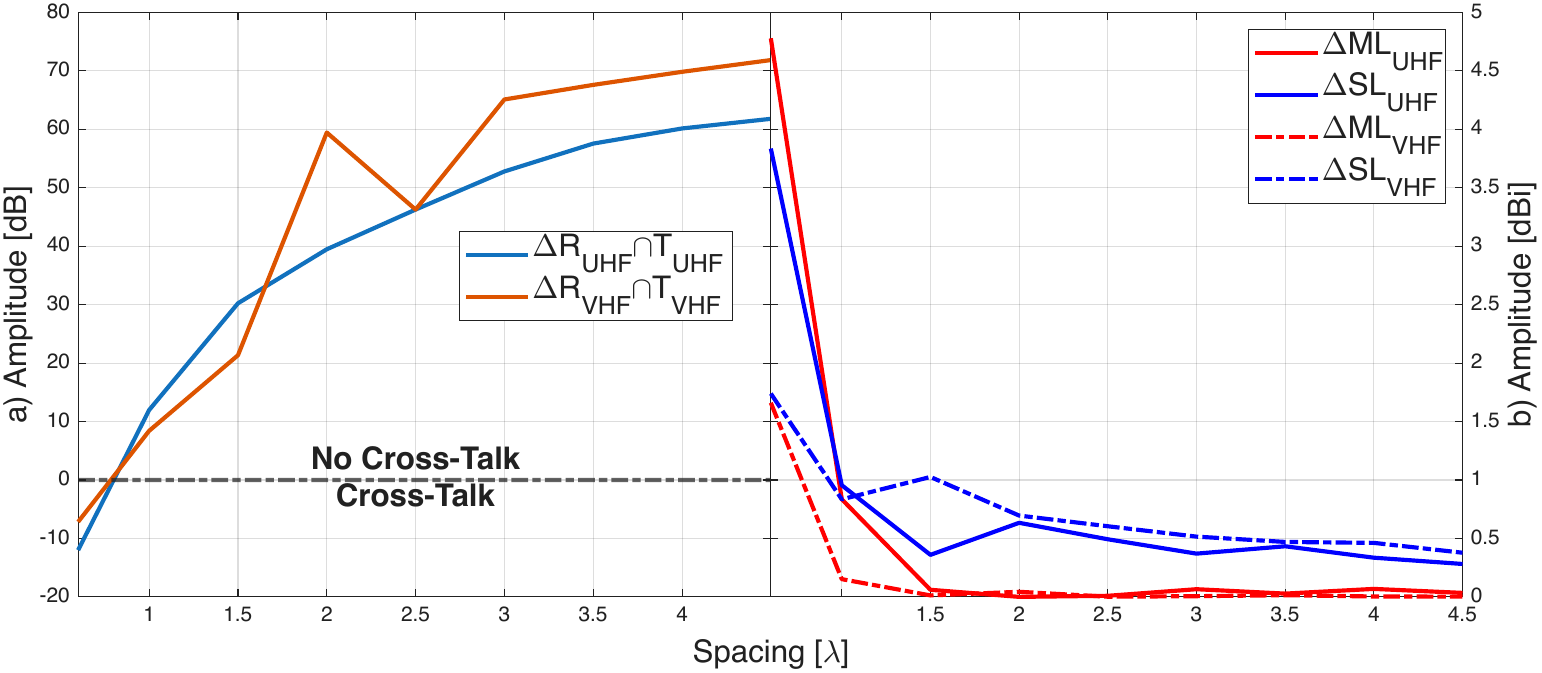}
    \caption{Spectral and radiative spacing analysis. 
    a) Cross-talk analysis for Yagi-UHF/VHF, b) Beam radiation analysis for custom and Matlab models.}
    \label{SLL_customVmatlabSpacing}
\end{figure}

Fig.~\ref{SLL_customVmatlabSpacing} summarizes the spectral and radiative spacing analyses over a range of separations to assess the validity of our custom model against the MATLAB model. Fig.~\ref{SLL_customVmatlabSpacing}a shows the maximum ratio between the $R_{spec}(f_0)$ resonant frequency and $T_{spec}(f_0)$ at the same frequency. We define crosstalk when there is overlap between $R_{spec}(f_0)$ and $T_{spec}(f_0)$ (as shown in Fig.~\ref{SLL_customVmatlab}a and ~\ref{SLL_customVmatlab}b). We observed that at low spacings, there is spectral crosstalk ($\Delta R_{spec}\cap T_{spec}<0$), but this crosstalk quickly diminishes for higher spacings. The line at 0\,dB represents the ``far field'' limit where we expect our purely-radiative analysis to be adequate.

Fig.~\ref{SLL_customVmatlabSpacing}b shows the ratio of beam pattern metrics between the custom and MATLAB models. We observe significant discrepancies at small spacings, which quickly diminish as the spacing increases.  This allows us to place quantitative bounds on our approximation: for antenna spacings $>\lambda$ we had cross-talk below $-10$\,dB, and errors in computed beam patterns $<1$\,dB.

\section{General Analysis}
\label{s:general-analysis}

\begin{figure}[t!]
    \centering
    \includegraphics[width=\columnwidth,clip=true]{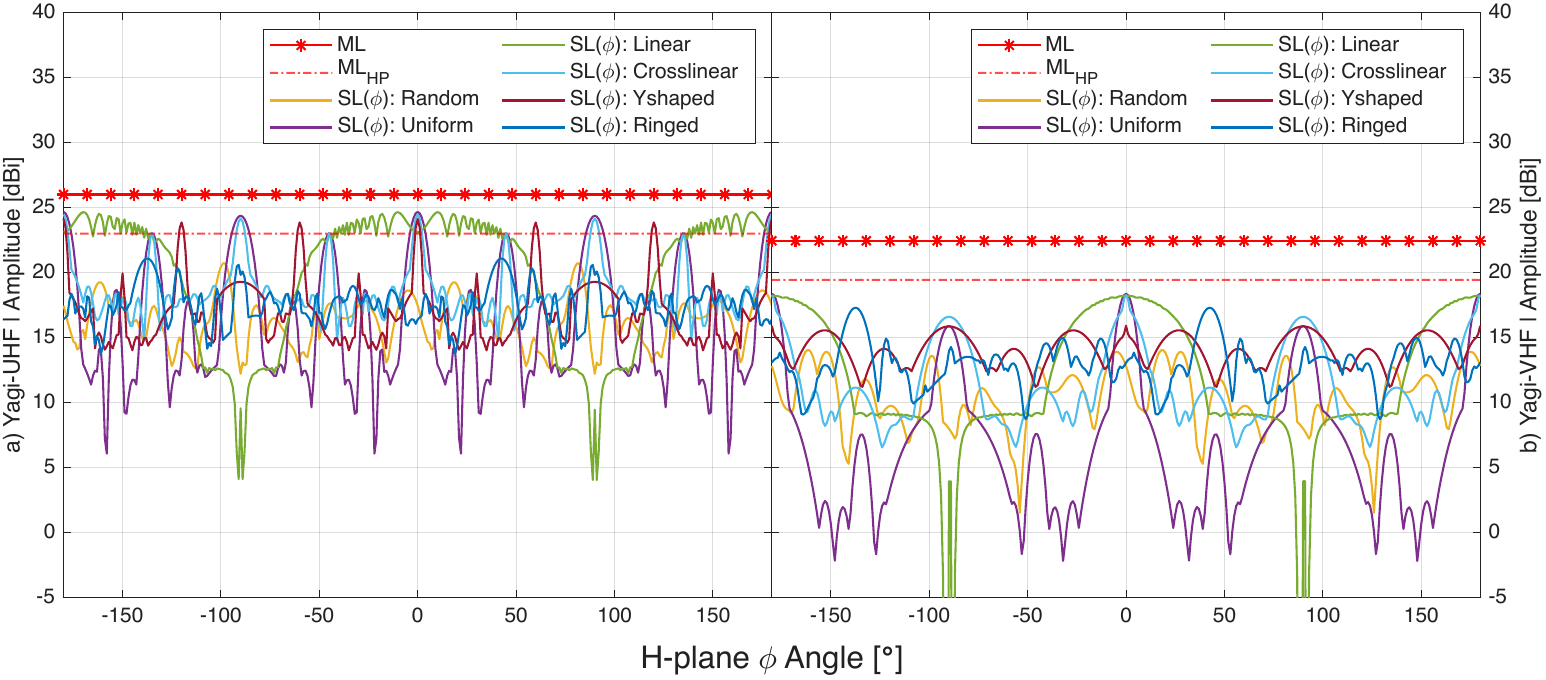}
    \caption{\textbf{General analysis} | Yagi-UHF/VHF phased array catalog.}
    \label{SLLSummary}
\end{figure}

The $\mathbf{ML}$ for the Yagi-UHF array catalog is 26\,dBi. The $\mathbf{ML}$ for the Yagi-VHF array catalog is 22.5\,dBi.

\textbf{Uniform Yagi-UHF arrays} had the following results: a $\mathbf{BW_{HP}}$ of 2.5$\degree$, an $\mathbf{SL(\phi_0)_{max}}$ of 24.7\,dBi, an $\mathbf{\langle SL(\phi) \rangle}$ of 18.57\,dBi, and a $\mathbf{MLC}$ ratio of 16.93\,dB.
The uniform Yagi-VHF array has the following results: a $\mathbf{BW_{HP}}$ of 8$\degree$, an $\mathbf{SL(\phi_0)_{max}}$ of 18.4\,dBi, an $\mathbf{\langle SL(\phi) \rangle}$ of 9.96\,dBi, and a $\mathbf{MLC}$ ratio of 13.6\,dB.
Uniform Yagi-UHF/VHF arrays are not well suited for satellite communications, as they had low H($\phi$)-plane $\mathbf{SL(\phi)}$ attenuation.

\textbf{Linear Yagi-UHF arrays} had the following results: a $\mathbf{BW_{HP}}$ of 1.51$\degree$, an $\mathbf{SL(\phi_0)_{max}}$ of 24.7\,dBi, an $\mathbf{\langle SL(\phi) \rangle}$ of 21.8\,dBi, and a $\mathbf{MLC}$ ratio of 17.96\,dB.
The linear Yagi-VHF array has the following results: a $\mathbf{BW_{HP}}$ of 3.7$\degree$, an $\mathbf{SL(\phi_0)_{max}}$ of 18.2\,dBi, an $\mathbf{\langle SL(\phi) \rangle}$ of 14.03\,dBi, and a $\mathbf{MLC}$ ratio of 15.14\,dB.
Linear Yagi-UHF/VHF arrays are also bad for satellite communications, as they had low H($\phi$)-plane $\mathbf{SL(\phi)}$ attenuation.

\begin{figure}[b!]
    \centering
    \includegraphics[width=\columnwidth,clip=true,height=6cm]{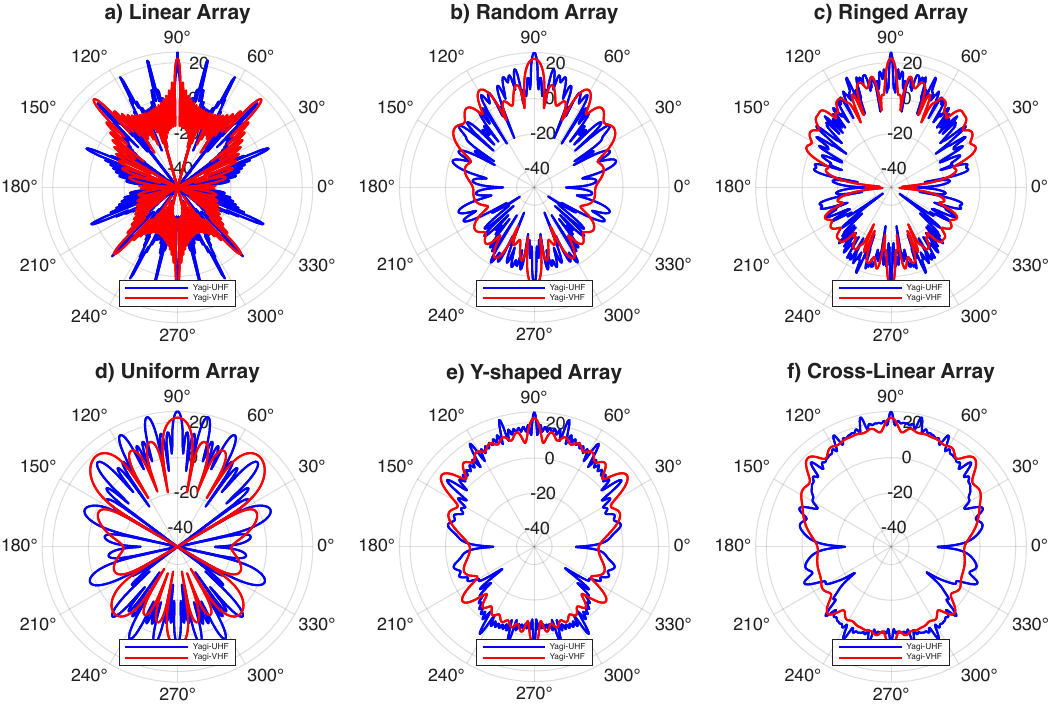}
    \caption{\textbf{E($\theta$)-plane beam pattern} | Yagi-UHF/VHF phased array catalog.}
    \label{BPslice_catalog_UV}
\end{figure}

\textbf{Cross-linear Yagi-UHF arrays} had the following results: a $\mathbf{BW_{HP}}$ of 1.5$\degree$, an $\mathbf{SL(\phi_0)_{max}}$ of 24.5\,dBi, an $\mathbf{\langle SL(\phi) \rangle}$ of 19.3\,dBi, and a $\mathbf{MLC}$ ratio of 17.6\,dB.
The cross-linear Yagi-VHF array has the following results: a $\mathbf{BW_{HP}}$ of 4.71$\degree$, an $\mathbf{SL(\phi_0)_{max}}$ of 18.3\,dBi, an $\mathbf{\langle SL(\phi) \rangle}$ of 12.47\,dBi, and a $\mathbf{MLC}$ ratio of 14.59\,dB.
Cross-linear Yagi-UHF/VHF arrays are also bad for satellite communications, as they had low H($\phi$)-plane $\mathbf{SL(\phi)}$ attenuation.

\textbf{Y-shaped Yagi-UHF arrays} had the following results: a $\mathbf{BW_{HP}}$ of 1.5$\degree$, an $\mathbf{SL(\phi_0)_{max}}$ of 24.1\,dBi, an $\mathbf{\langle SL(\phi) \rangle}$ of 17.81\,dBi, and a $\mathbf{MLC}$ ratio of 17.8\,dB.
The Y-shaped Yagi-VHF array has the following results: a $\mathbf{BW_{HP}}$ of 3.5$\degree$, an $\mathbf{SL(\phi_0)_{max}}$ of 15.9\,dBi, an $\mathbf{\langle SL(\phi) \rangle}$ of 14.22\,dBi, and a $\mathbf{MLC}$ ratio of 14.88\,dB.
Y-shaped Yagi-UHF/VHF arrays are also bad for satellite communications, as they had low H($\phi$)-plane $\mathbf{SL(\phi)}$ attenuation.

\textbf{Ringed Yagi-UHF arrays} had the following results: a $\mathbf{BW_{HP}}$ of 1.5$\degree$, an $\mathbf{SL(\phi_0)_{max}}$ of 21.1\,dBi, an $\mathbf{\langle SL(\phi) \rangle}$ of 17.8\,dBi, and a $\mathbf{MLC}$ ratio of 18.2\,dB.
The ringed Yagi-VHF array has the following results: a $\mathbf{BW_{HP}}$ of 3.5$\degree$, an $\mathbf{SL(\phi_0)_{max}}$ of 17.3\,dBi, an $\mathbf{\langle SL(\phi) \rangle}$ of 13.3\,dBi, and a $\mathbf{MLC}$ ratio of 15.51\,dB.
Ringed Yagi-UHF/VHF arrays are well suited for satellite communications, with high H($\phi$)-plane $\mathbf{SL(\phi)}$ attenuation.

\textbf{Random Yagi-UHF arrays} had the following results: a $\mathbf{BW_{HP}}$ of 2.26$\degree$, an $\mathbf{SL(\phi_0)_{max}}$ of 20.7\,dBi, an $\mathbf{\langle SL(\phi) \rangle}$ of 16.6\,dBi, and a $\mathbf{MLC}$ ratio of 17.42\,dB.
The random Yagi-VHF array has the following results: a $\mathbf{BW_{HP}}$ of 6.24$\degree$, an $\mathbf{SL(\phi_0)_{max}}$ of 14.1\,dBi an $\mathbf{\langle SL(\phi) \rangle}$ of 10.9\,dBi, and a $\mathbf{MLC}$ ratio of 14.28\,dB.
Random Yagi-UHF/VHF sets are good for SATCOM as they had high H($\phi$)-plane $\mathbf{SL(\phi)}$ attenuation.

\section{Array Element Sweep Analysis}
\label{s:array-element-sweep-analysis}

\begin{figure}[b!]
    \centering
    \includegraphics[width=\columnwidth,clip=true]{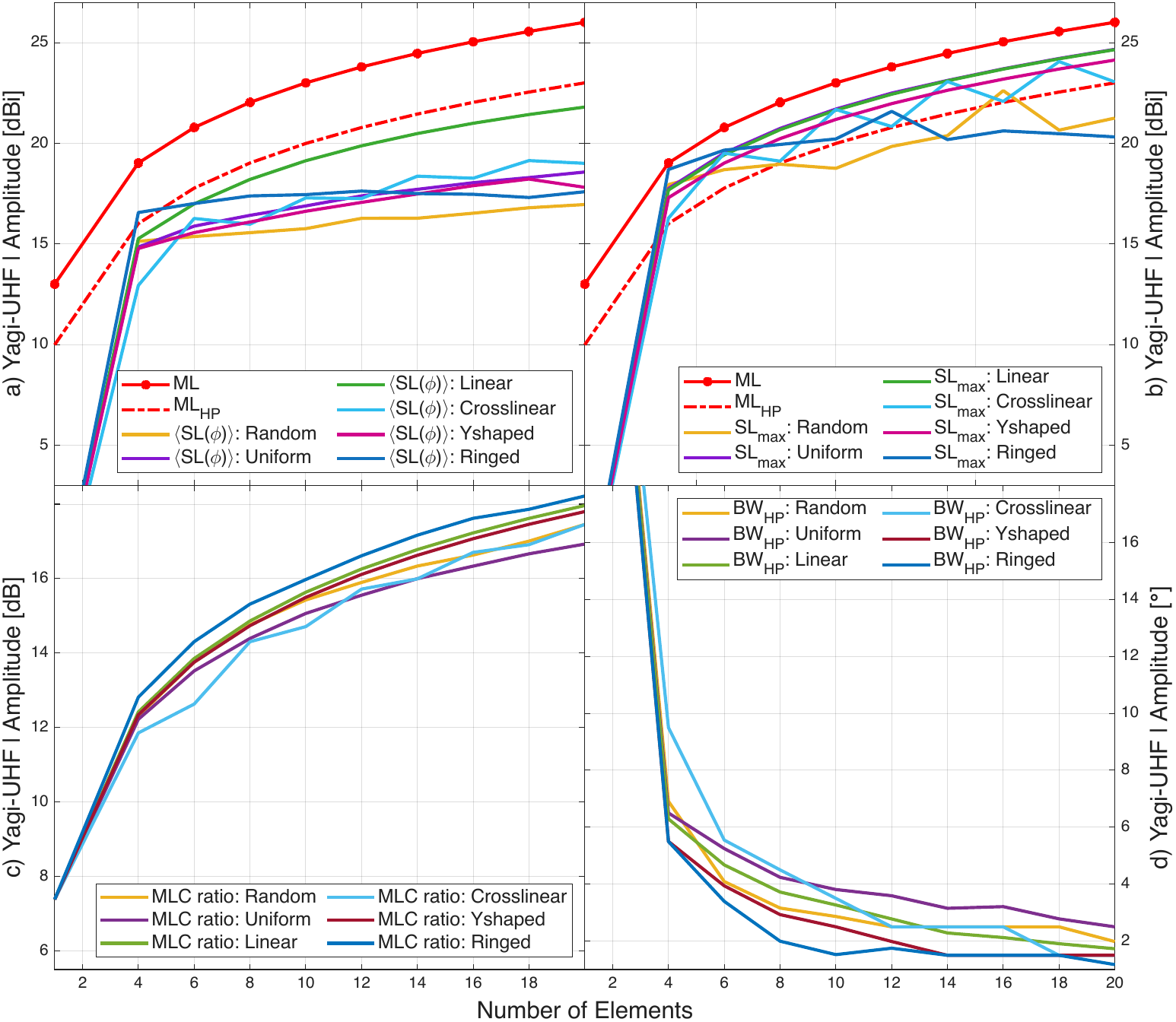}
    \caption{\textbf{Element sweep analysis} | Yagi-UHF phased array catalog: a) $\mathbf{\langle SL(\phi) \rangle}$, b) $\mathbf{SL(\phi_0)_{max}}$, c) $\mathbf{MLC}$ ratio, and d) $\mathbf{BW_{HP}}$.}
    \label{Nsweep_YagiUHF}
\end{figure}
\begin{figure}[t!]
    \centering
    \includegraphics[width=\columnwidth,clip=true]{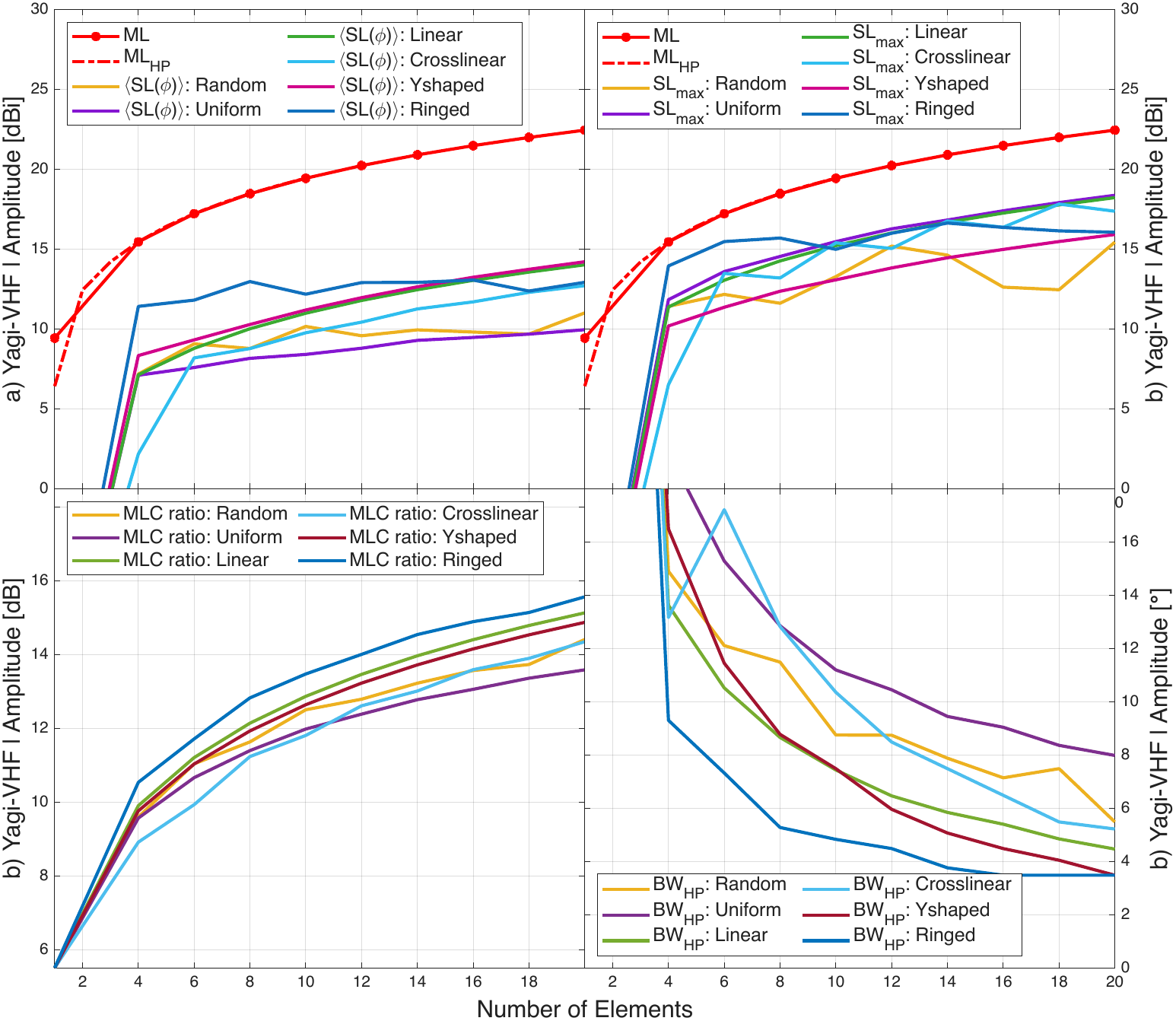}
    \caption{\textbf{Element sweep analysis} | Yagi-VHF phased array catalog: a) $\mathbf{\langle SL(\phi) \rangle}$, b) $\mathbf{SL(\phi_0)_{max}}$, c) $\mathbf{MLC}$ ratio, and d) $\mathbf{BW_{HP}}$.}
    \label{Nsweep_YagiVHF}
\end{figure}

\textbf{A. $\mathbf{\langle SL(\phi) \rangle}$ Analysis}
Fig.~\ref{Nsweep_YagiUHF}a shows the $\mathbf{ML}$, $\mathbf{ML_{HP}}$, and the $\mathbf{\langle SL(\phi) \rangle}$ behavior for a Yagi-UHF phased array catalog.
All layouts exhibit a sharp increase $\mathbf{\langle SL(\phi) \rangle}$ in 4 elements, followed by a stable growth in large numbers. The 20-element random array achieved the lowest $\mathbf{\langle SL(\phi) \rangle}$, and the linear array was the worst performer.
Fig.~\ref{Nsweep_YagiVHF}a shows the $\mathbf{ML}$, $\mathbf{ML_{HP}}$, and the $\mathbf{\langle SL(\phi) \rangle}$ behavior for a Yagi-VHF phased array catalog.
All layouts exhibit a sharp increase $\mathbf{\langle SL(\phi) \rangle}$ in 4 elements, followed by a stable growth in large numbers. The uniform and random array layouts achieved the lowest $\mathbf{\langle SL(\phi) \rangle}$. The Y-shaped layout shows the highest $\mathbf{\langle SL(\phi) \rangle}$.

\textbf{B. $\mathbf{SL(\phi_0)_{max}}$ Analysis}
Fig.~\ref{Nsweep_YagiUHF}b shows the $\mathbf{ML}$, $\mathbf{ML_{HP}}$, and $\mathbf{SL(\phi_0)_{max}}$ behavior for a Yagi-UHF phased array catalog.
All layouts had a sharp increase in $\mathbf{SL(\phi_0)_{max}}$ at first, followed by stable growth. nonstructured layouts achieved the lowest $\mathbf{SL(\phi_0)_{max}}$. The other layouts showed a higher $\mathbf{SL(\phi_0)_{max}}$ trend. nonstructured layouts' $\mathbf{SL(\phi_0)_{max}}$ surpasses the $\mathbf{ML_{HP}}$ between 4--10 elements, whereas for the other layouts $\mathbf{SL(\phi_0)_{max}}$ surpasses the $\mathbf{ML_{HP}}$ from 4--20 elements. 
Fig.~\ref{Nsweep_YagiVHF}b shows the $\mathbf{ML}$, $\mathbf{ML_{HP}}$, and $\mathbf{SL(\phi_0)_{max}}$ behavior for a Yagi-VHF phased array catalog.
All layouts had a sharp increase in $\mathbf{SL(\phi_0)_{max}}$ at 4 elements, followed by stable growth for larger numbers. The random, Y-shaped, and ringed layouts achieved the lowest $\mathbf{SL(\phi_0)_{max}}$. The other layouts had a higher $\mathbf{SL(\phi_0)_{max}}$. The only intersection between the $\mathbf{ML_{HP}}$ and $\mathbf{SL(\phi_0)_{max}}$ occurred for the ringed array from 4 to 8 elements. This indicates a high efficiency for the $\mathbf{SL(\phi_0)_{max}}$ metric overall.

\textbf{C. $\mathbf{MLC}$ ratio Analysis}
Fig.~\ref{Nsweep_YagiUHF}c shows the $\mathbf{MLC}$ ratio behavior for a Yagi-UHF phased array catalog. This increases throughout the element sweep for all layouts. The ringed array had the highest $\mathbf{MLC}$, and the uniform array had the lowest $\mathbf{MLC}$. We observe a $6$--$60\times$ $\mathbf{ML}$-$\mathbf{\langle BP \rangle}$ multiplier.
Fig.~\ref{Nsweep_YagiVHF}c shows the $\mathbf{MLC}$ ratio behavior for a Yagi-VHF phased array catalog. This increases throughout the element sweep for all layouts. The ringed array has the highest $\mathbf{MLC}$, and the uniform array has the lowest $\mathbf{MLC}$. We observe a $3$--$30\times$ $\mathbf{ML}$-$\mathbf{\langle BP \rangle}$ multiplier.

\textbf{D. $\mathbf{BW_{HP}}$ Analysis}
Fig.~\ref{Nsweep_YagiUHF}d shows the $\mathbf{BW_{HP}}$ trend for a Yagi-UHF array catalog. All layouts had a decreasing, low-deviating $\mathbf{BW_{HP}}$ trend. The ringed array had the lowest $\mathbf{BW_{HP}}$, whereas the uniform array had the highest.
Fig.~\ref{Nsweep_YagiVHF}d shows the $\mathbf{BW_{HP}}$ trend for a Yagi-VHF array catalog. All layouts had a decreasing, low-deviating $\mathbf{BW_{HP}}$ trend. The ringed array had the lowest $\mathbf{BW_{HP}}$, whereas the uniform array had the highest.

\begin{figure}[t!]
    \centering
    \includegraphics[width=\columnwidth,clip=true]{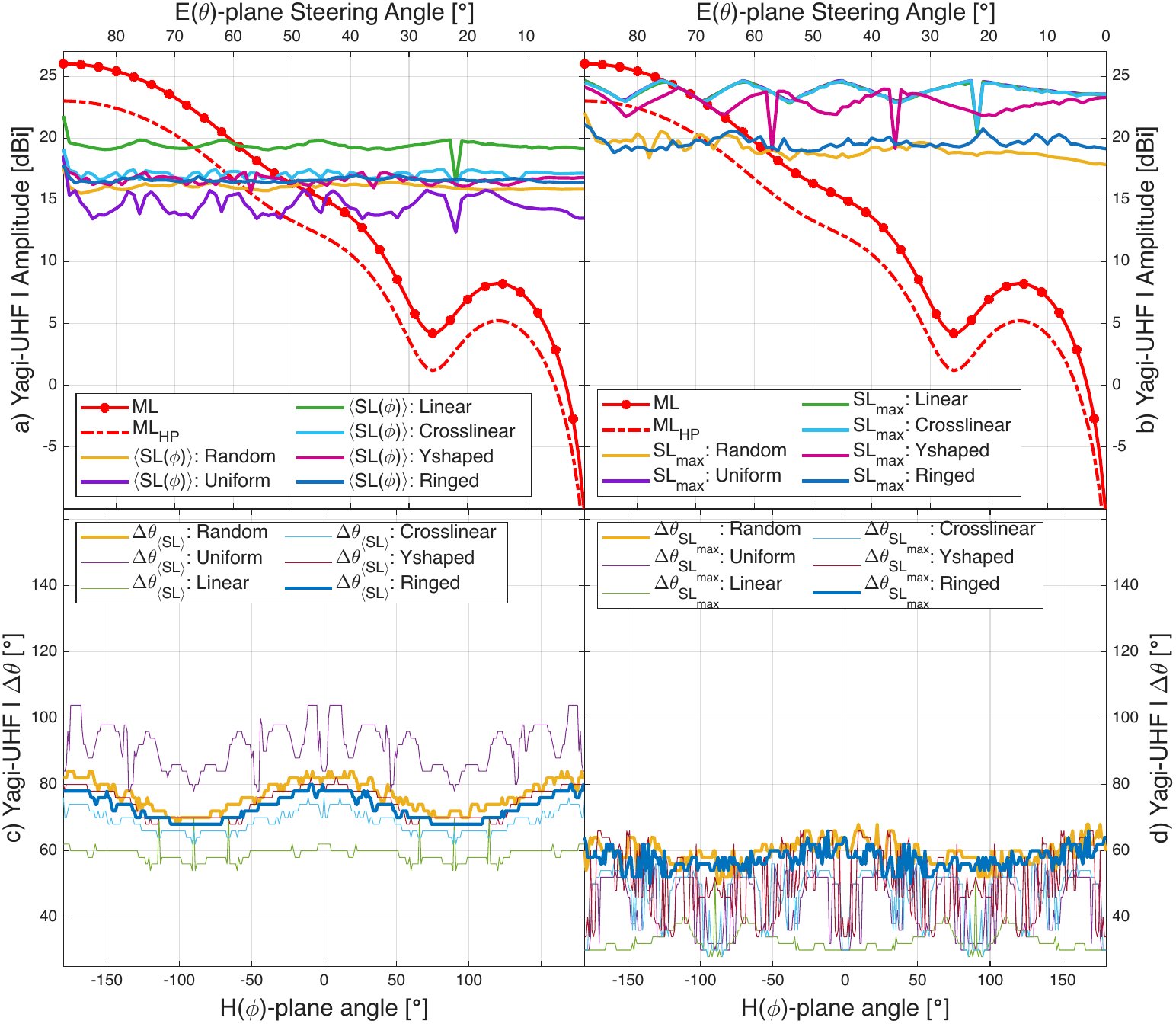}
    \caption{\textbf{E($\theta$)-plane electronic steering sweep analysis} | Yagi-UHF phased array catalog: a) $\mathbf{\langle SL(\phi) \rangle}$, b) $\mathbf{SL(\phi_0)_{max}}$. \textbf{E($\theta$)-H($\phi$)-plane electronic steering sweep analysis} | Yagi-UHF phased array catalog: c) $\mathbf{\Delta\theta_{\langle SL\rangle}}$ ratio, and d) $\mathbf{\Delta\theta_{SL_{max}}}$.}
    \label{Esteer_SL_YagiUHF}
\end{figure}

\section{E($\theta$)-plane Electronic Steering Analysis}
\label{E-plane-electronic-steering-analysis}

E($\theta$)-plane beam steering on the phased array beam pattern has the following effects: All lobes shift toward the steering angle, centered at $\mathbf{ML}$. Lobes pointing at high/low E($\theta$)-plane angles gain/lose intensity.
The Yagi-UHF array catalog $\mathbf{ML}$ decreases when steered off-zenith, but with a bump at 25\degree{} elevation when the $\mathbf{ML}$ starts to merge with the back-lobe ($\mathbf{BL}$). The Yagi-VHF catalog $\mathbf{ML}$ showed a steady decline.

\begin{figure}[t!]
    \centering
    \includegraphics[width=\columnwidth,clip=true]{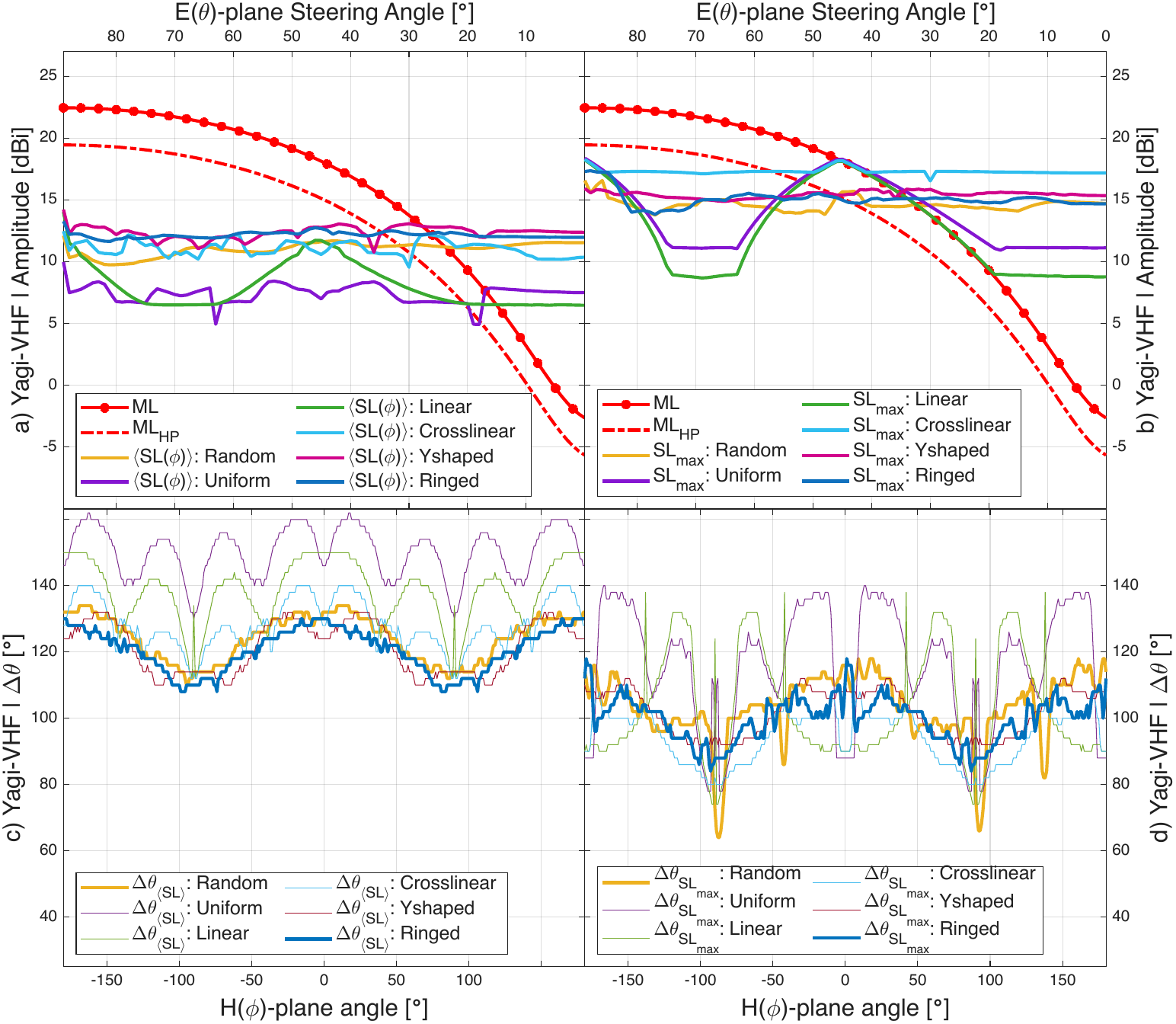}
    \caption{\textbf{E($\theta$)-plane electronic steering sweep analysis} | Yagi-VHF phased array catalog: a) $\mathbf{\langle SL(\phi) \rangle}$, b) $\mathbf{SL(\phi_0)_{max}}$. \textbf{E($\theta$)-H($\phi$)-plane electronic steering sweep analysis} | Yagi-VHF phased array catalog: c) $\mathbf{\Delta\theta_{\langle SL\rangle}}$ ratio, and d) $\mathbf{\Delta\theta_{SL_{max}}}$.}
    \label{Esteer_SL_YagiVHF}
\end{figure}

\textbf{A. $\mathbf{\langle SL(\phi) \rangle}$ Analysis}
Fig.~\ref{Esteer_SL_YagiUHF}a shows the $\mathbf{ML}$, $\mathbf{ML_{HP}}$, and $\mathbf{\langle SL(\phi) \rangle}$ behavior for a Yagi-UHF phased array catalog. All array layouts had constant low-fluctuating $\mathbf{\langle SL(\phi) \rangle}$. The uniform array had the lowest $\mathbf{\langle SL(\phi) \rangle}$, whereas the linear array had the highest.
Fig.~\ref{Esteer_SL_YagiVHF}a shows the $\mathbf{ML}$, $\mathbf{ML_{HP}}$, and $\mathbf{\langle SL(\phi) \rangle}$ behavior for a Yagi-VHF phased array catalog. All array layouts maintain similar $\mathbf{\langle SL(\phi) \rangle}$. The Y-shaped and ringed layouts had the highest $\mathbf{\langle SL(\phi) \rangle}$. The uniform and linear layouts had the lowest $\mathbf{\langle SL(\phi) \rangle}$, though the latter has a significant bump at elevations 40\degree--50\degree.

\textbf{B. $\mathbf{\Delta\theta}$ for $\mathbf{\langle SL(\phi)\rangle}$}
Fig.~\ref{Esteer_SL_YagiUHF}c shows the $\mathbf{\Delta\theta}$ of $\mathbf{\langle SL(\phi)\rangle}$ metric for a Yagi-UHF phased array catalog. The metric $\mathbf{\Delta\theta}$ is not H($\phi$)-plane invariant. Although nonstructured arrays do not had the highest $\mathbf{\Delta\theta}$, they do had the lowest fluctuations. The uniform array had the highest $\mathbf{\Delta\theta}$, but with large fluctuations. 
Fig.~\ref{Esteer_SL_YagiVHF}c shows the $\mathbf{\Delta\theta}$ of $\mathbf{\langle SL(\phi)\rangle}$ for a Yagi-VHF phased array catalog. The $\mathbf{\Delta\theta}$ is not H($\phi$)-plane invariant. Again, nonstructured arrays do not had the highest $\mathbf{\Delta\theta}$, but had the lowest fluctuations. Structured arrays, in particular uniform and linear, had the highest $\mathbf{\Delta\theta}$, but also had large fluctuations.

\textbf{C. $\mathbf{SL(\phi_0)_{max}}$ Analysis}
Fig.~\ref{Esteer_SL_YagiUHF}b shows the $\mathbf{ML}$, $\mathbf{ML_{HP}}$, and $\mathbf{SL(\phi_0)_{max}}$ behavior for Yagi-UHF phased array catalog. nonstructured layouts had the lowest $\mathbf{SL(\phi_0)_{max}}$. Structured arrays had the highest $\mathbf{SL(\phi_0)_{max}}$ throughout the electronic steering sweep. 
Fig.~\ref{Esteer_SL_YagiVHF}b shows the $\mathbf{ML}$, $\mathbf{ML_{HP}}$, and $\mathbf{SL(\phi_0)_{max}}$ behavior for a Yagi-VHF phased array catalog. The linear and uniform layouts had the lowest $\mathbf{SL(\phi_0)_{max}}$, but with a significant increase at 40\degree--60\degree elevations, whereas cross-linear arrays had the highest.

\textbf{D. $\mathbf{\Delta\theta}$ for $\mathbf{SL(\phi_0)_{max}}$}
Fig.~\ref{Esteer_SL_YagiUHF}d shows the $\mathbf{\Delta\theta}$ of $\mathbf{SL(\phi_0)_{max}}$ for Yagi-UHF arrays with E($\theta$)-plane beam steering sweeps in the H($\phi$)-plane. The $\mathbf{\Delta\theta}$ is not H($\phi$)-plane invariant. nonstructured layouts had the highest $\mathbf{\Delta\theta}$, and with small fluctuations. Structured arrays had lower $\mathbf{\Delta\theta}$ with large fluctuations. 
Fig.~\ref{Esteer_SL_YagiVHF}d shows the $\mathbf{\Delta\theta}$ of $\mathbf{SL(\phi_0)_{max}}$ for Yagi-VHF arrays with E($\theta$)-plane beam steering sweeps in the H($\phi$)-plane. The $\mathbf{\Delta\theta}$ is not H($\phi$)-plane invariant. nonstructured arrays had moderate $\mathbf{\Delta\theta}$, with small fluctuations. Structured arrays, specifically uniform and linear, had the highest $\mathbf{\Delta\theta}$, but with deep reductions at some H-plane angles.

\begin{figure}[t!]
    \centering
    \includegraphics[width=\columnwidth,clip=true]{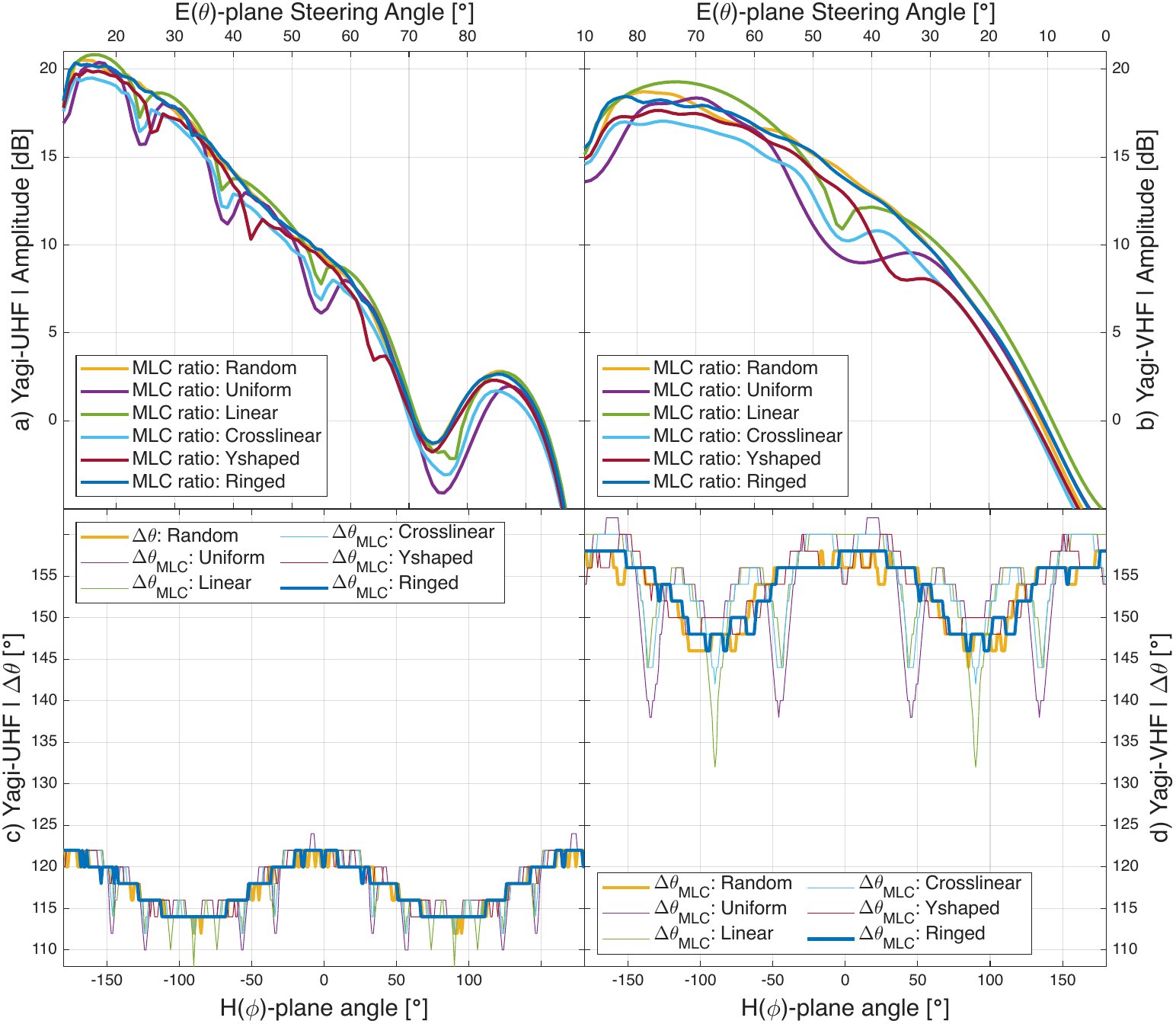}
    \caption{\textbf{E($\theta$)-plane electronic steering sweep analysis} phased array catalog: a) $\mathbf{MLC}$ for Yagi-UHF, b) $\mathbf{MLC}$ for Yagi-VHF. \textbf{E($\theta$)-H($\phi$)-plane electronic steering sweep analysis} phased array catalog: c) $\mathbf{\Delta\theta_{MLC}}$ for Yagi-UHF, and d) $\mathbf{\Delta\theta_{MLC}}$ for Yagi-VHF.}
    \label{Esteer_MLC_YagiUV}
\end{figure}

\textbf{E. $\mathbf{MLC}$ ratio Analysis}
Fig.~\ref{Esteer_MLC_YagiUV}a shows the $\mathbf{MLC}$ ratio behavior for a Yagi-UHF phased array catalog. All array layouts had low-deviating, decreasing $\mathbf{MLC}$ ratio throughout the E($\theta$)-plane. The sweep's start has a $100\times$ $\mathbf{ML}$-$\mathbf{\langle BP \rangle}$ multiplier. The sweep's end has a $0.005\times$ $\mathbf{ML}$-$\mathbf{\langle BP \rangle}$ multiplier. The $\mathbf{MLC}$ ratio remains $>1$ for all elevations above $30\degree$.
Fig.~\ref{Esteer_MLC_YagiUV}b shows the $\mathbf{MLC}$ ratio behavior for a Yagi-VHF phased array catalog. All array layouts had low-deviating, decreasing $\mathbf{MLC}$ ratio throughout the E($\theta$)-plane. The sweep's start has a $30\times$ $\mathbf{ML}$-$\mathbf{\langle BP \rangle}$ multiplier. The sweep's end has a $0.19\times$ $\mathbf{ML}$-$\mathbf{\langle BP \rangle}$ multiplier. The $\mathbf{MLC}$ ratio remains $>1$ for all elevations above $10\degree$.

\begin{figure}[b!]
    \centering
    \includegraphics[width=\columnwidth,clip=true,height=3.75cm]{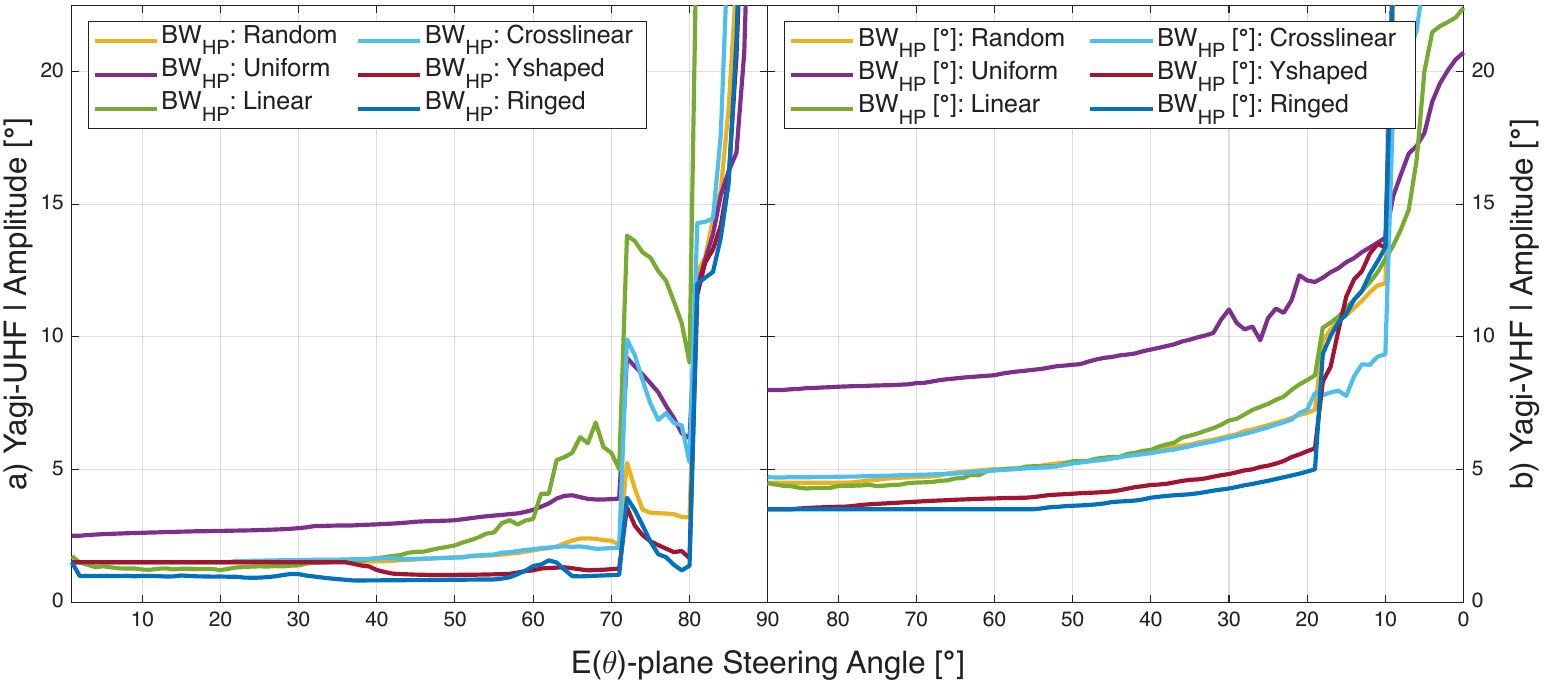}
    \caption{\textbf{E($\theta$)-plane electronic steering sweep analysis}: a) $\mathbf{BW_{HP}}$ for Yagi-UHF array catalog, b) $\mathbf{BW_{HP}}$ for Yagi-VHF array catalog.}
    \label{Esteer_HPBW}
\end{figure}

\textbf{F. $\mathbf{\Delta\theta}$ for MLC ratio}
Fig.~\ref{Esteer_MLC_YagiUV}c shows the $\mathbf{\Delta\theta}$ for $\mathbf{MLC}$ ratio for a Yagi-UHF arrays with E($\theta$)-plane beam steering sweeps across the H($\phi$)-plane. The metric $\mathbf{\Delta\theta}$ is not invariant across the H($\phi$)-plane plane for the catalog. nonstructured arrays had the highest $\mathbf{\Delta\theta}$ levels with the lowest fluctuations; whereas structured arrays had the lowest overall $\mathbf{\Delta\theta}$ and highest fluctuations. 
Fig.~\ref{Esteer_MLC_YagiUV}d shows the $\mathbf{\Delta\theta}$ for $\mathbf{MLC}$ ratio for a Yagi-VHF phased arrays with E($\theta$)-plane beam steering sweeps across the H($\phi$)-plane. The metric $\mathbf{\Delta\theta}$ is not invariant across the H($\phi$)-plane for the catalog. Although nonstructured arrays don't had the highest $\mathbf{\Delta\theta}$, they present the lowest variation. By contrast, structured arrays typically had the highest $\mathbf{\Delta\theta}$ but with steep reductions at some H-plane angles.

\textbf{G. $\mathbf{BW_{HP}}$ Analysis}
Fig.~\ref{Esteer_HPBW}a shows the $\mathbf{BW_{HP}}$ for a Yagi-UHF array catalog. All layouts had a steady, low-variation $\mathbf{BW_{HP}}$ through the E($\theta$)-plane down to 20\degree elevation, then a sharp increase as the main lobe overlaps with the $\mathbf{BL}$. The random, ringed, and Y-shaped array layouts had the smallest $\mathbf{BW_{HP}}$, and the uniform array had the largest.
Fig.~\ref{Esteer_HPBW}b shows the $\mathbf{BW_{HP}}$ for a Yagi-VHF array catalog. All layouts had a steady, low-variation $\mathbf{BW_{HP}}$ through the E($\theta$)-plane down to 20\degree elevation, then a sharp increase as the main lobe overlaps with the $\mathbf{BL}$. The ringed, Y-shaped, and cross-linear layouts had the smallest $\mathbf{BW_{HP}}$, and the uniform and linear layouts had the highest.

\section{Electronic and Mechanical Steering}
\label{s:electronic-and-mechanical-steering}

\begin{figure}[b!]
    \centering
    \includegraphics[width=\columnwidth,clip=true]{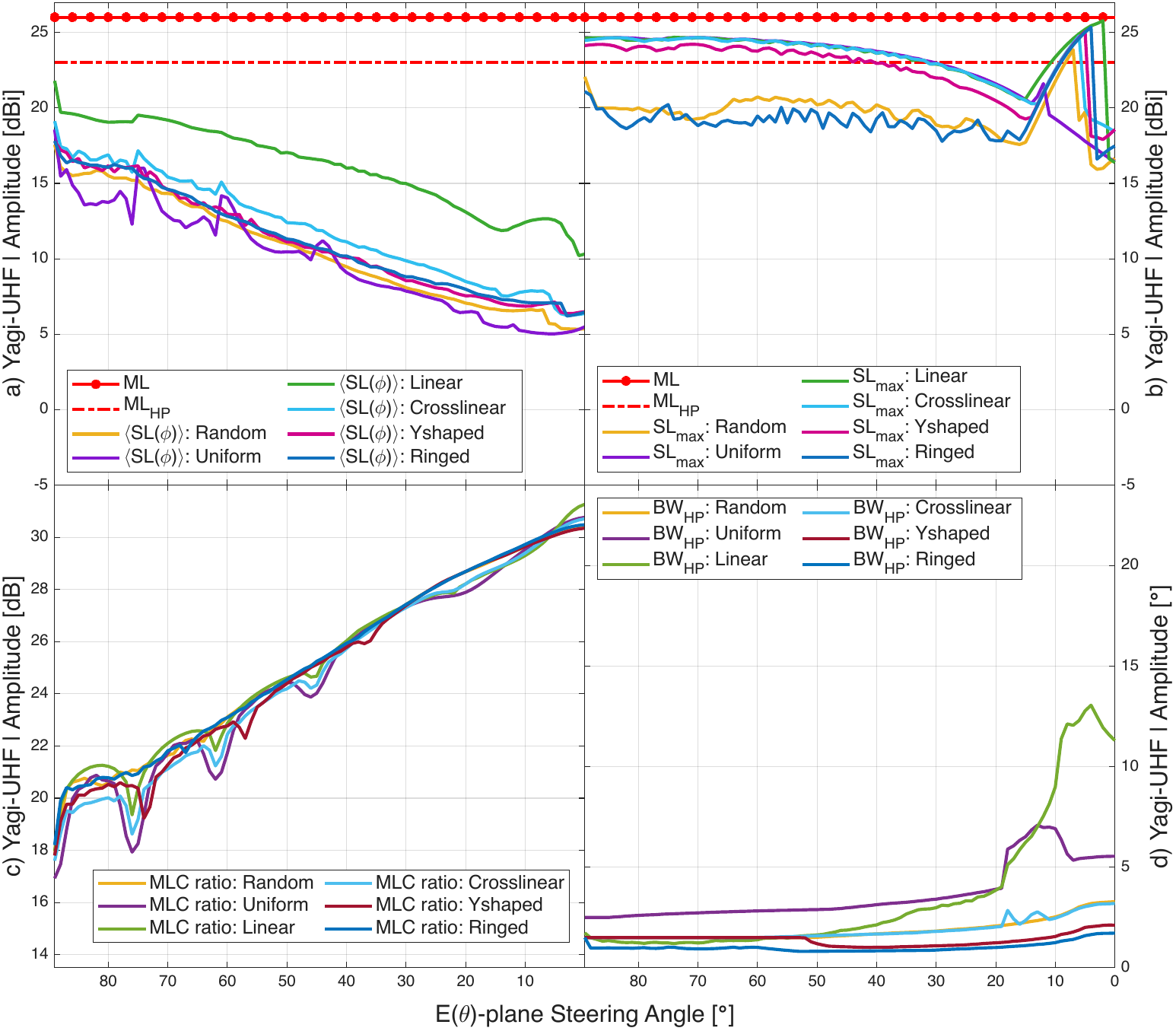}
    \caption{\textbf{E($\theta$)-plane electro-mechanical steering analysis} | Yagi-UHF array catalog: a) $\mathbf{\langle SL(\phi) \rangle}$, b) $\mathbf{SL(\phi_0)_{max}}$, c) $\mathbf{MLC}$ ratio, and d) $\mathbf{BW_{HP}}$.}
    \label{EMsteer_YagiUHF}
\end{figure}

By integrating electronic and mechanical steering, the advantages of both can be achieved while mitigating their respective drawbacks. Since $\mathbf{ML}$ and $\mathbf{SL}$ match the mechanical orientation of each antenna, lobes retain their intensity, avoiding the attenuation effects seen in purely electronic steering: it eliminates the cosine weighting factor in $\mathbf{ML}$ and $\mathbf{ML_{HP}}$. This obviates the $\Delta\theta$ considerations from the previous section, since the $\mathbf{ML}$ will always exceed the $\mathbf{SL}$.

\begin{figure}[t!]
    \centering
    \includegraphics[width=\columnwidth,clip=true]{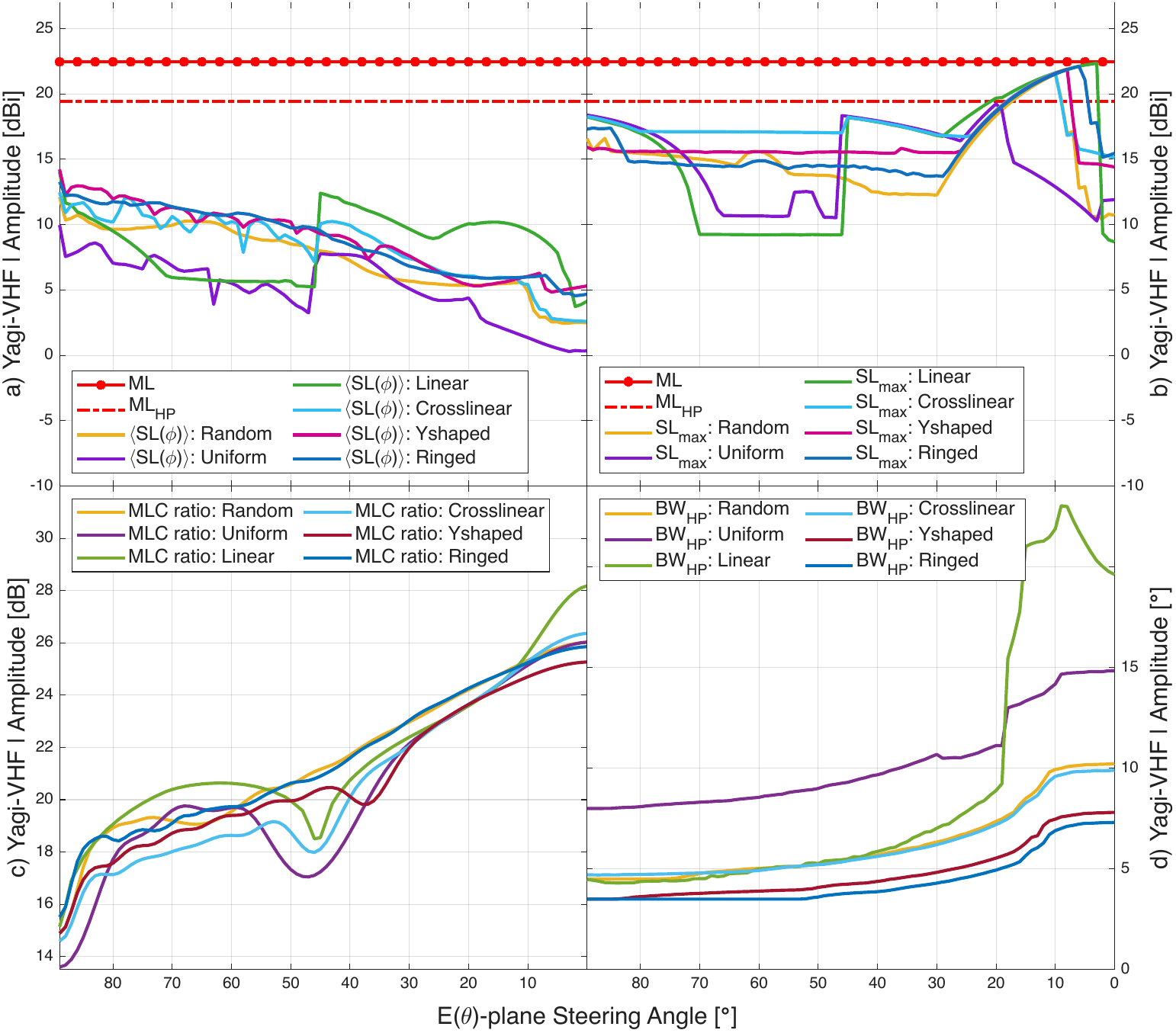}
    \caption{\textbf{E($\theta$)-plane electro-mechanical steering analysis} | Yagi-VHF array catalog: a) $\mathbf{\langle SL(\phi) \rangle}$, b) $\mathbf{SL(\phi_0)_{max}}$, c) $\mathbf{MLC}$ ratio, and d) $\mathbf{BW_{HP}}$.}
    \label{EMsteer_YagiVHF}
\end{figure}

\textbf{A. $\mathbf{\langle SL(\phi) \rangle}$ Analysis}
Fig.~\ref{EMsteer_YagiUHF}a shows the $\mathbf{ML}$ and $\mathbf{\langle SL(\phi) \rangle}$ trend for a Yagi-UHF array catalog. All array layouts had decreasing $\mathbf{\langle SL(\phi) \rangle}$. 
Uniform and random array layouts had the lowest $\mathbf{\langle SL(\phi) \rangle}$, whereas linear arrays had the highest $\mathbf{\langle SL(\phi) \rangle}$. 
Fig.~\ref{EMsteer_YagiVHF}a shows the $\mathbf{ML}$ and $\mathbf{\langle SL(\phi) \rangle}$ trend for a Yagi-VHF phased array catalog. All array layouts had decreasing $\mathbf{\langle SL(\phi) \rangle}$. Uniform arrays had the lowest $\mathbf{\langle SL(\phi) \rangle}$, whereas linear arrays had the highest.

\textbf{B. $\mathbf{SL(\phi_0)_{max}}$ Analysis}
Fig.~\ref{EMsteer_YagiUHF}b shows the $\mathbf{ML}$, $\mathbf{ML_{HP}}$, and $\mathbf{SL(\phi_0)_{max}}$ behavior for a Yagi-UHF phased array catalog. nonstructured arrays had the lowest $\mathbf{SL(\phi_0)_{max}}$ E($\theta$)-plane levels, and structured arrays had the highest $\mathbf{SL(\phi_0)_{max}}$ E($\theta$)-plane levels. The sudden rise in $\mathbf{SL}$ for low elevations occurs when they overlap with the $\mathbf{BL}$.
Fig.~\ref{EMsteer_YagiVHF}b shows the $\mathbf{ML}$, $\mathbf{ML_{HP}}$, and $\mathbf{SL(\phi_0)_{max}}$ behavior for a Yagi-VHF array catalog. nonstructured sets had the lowest $\mathbf{SL(\phi_0)_{max}}$ E($\theta$)-plane levels. Structured arrays had high, and highly variable, $\mathbf{SL(\phi_0)_{max}}$ E($\theta$)-plane levels.

\textbf{C. $\mathbf{MLC}$ ratio Analysis}
Fig.~\ref{EMsteer_YagiUHF}c shows the $\mathbf{MLC}$ ratio behavior for a Yagi-UHF array catalog. Because $\mathbf{ML}$ is maintained for electronic-mechanical steering and $\mathbf{SL}$ is attenuated, the $\mathbf{MLC}$ ratio for the Yagi-UHF array catalog increases away from the zenith. The sweep's start has a $63\times$ $\mathbf{ML}$-$\mathbf{\langle BP \rangle}$ multiplier. The sweep's end has a $1250\times$ $\mathbf{ML}$-$\mathbf{\langle BP \rangle}$ multiplier. 
Fig.~\ref{EMsteer_YagiVHF}c shows the $\mathbf{MLC}$ ratio behavior for a Yagi-VHF phased array catalog. As above, the conservation of $\mathbf{ML}$ and attenuation of $\mathbf{SL}$ means the $\mathbf{MLC}$ ratio for the Yagi-UHF array catalog increases away from the zenith. The sweep's start has a $31\times$ $\mathbf{ML}$-$\mathbf{\langle BP \rangle}$ multiplier. The sweep's end has a $400\times$ $\mathbf{ML}$-$\mathbf{\langle BP \rangle}$ multiplier.

\textbf{D. $\mathbf{BW_{HP}}$ Analysis}
Fig.~\ref{EMsteer_YagiUHF}d shows the $\mathbf{BW_{HP}}$ behavior for a Yagi-UHF array catalog. All layouts maintain constant $\mathbf{BW_{HP}}$ throughout most of the steering angle sweep, with a sudden increase at 20\degree as the main lobe and $\mathbf{BL}$ merge. The ringed array had the lowest $\mathbf{BW_{HP}}$, and the linear array had the highest $\mathbf{BW_{HP}}$. 
Fig.~\ref{EMsteer_YagiVHF}d shows the $\mathbf{BW_{HP}}$ behavior for a Yagi-VHF array catalog. All layouts maintain constant $\mathbf{BW_{HP}}$ throughout most of the steering angle sweep, again with an increase at 20\degree due to the $\mathbf{BL}$. The ringed array had the lowest $\mathbf{BW_{HP}}$, and the linear array had the highest.

\section{Array Density Analysis}
\label{s:array-density-analysis}

Scaling the distance between elements does not change the main lobe peak response for any given direction (in this case, the zenith). The $\mathbf{ML}$ ($\sim$26\,dBi) and $\mathbf{ML_{HP}}$ ($\sim$22.5\,dBi) values remained constant throughout the sweep.

\begin{figure}[t!]
    \centering
    \includegraphics[width=\columnwidth,clip=true]{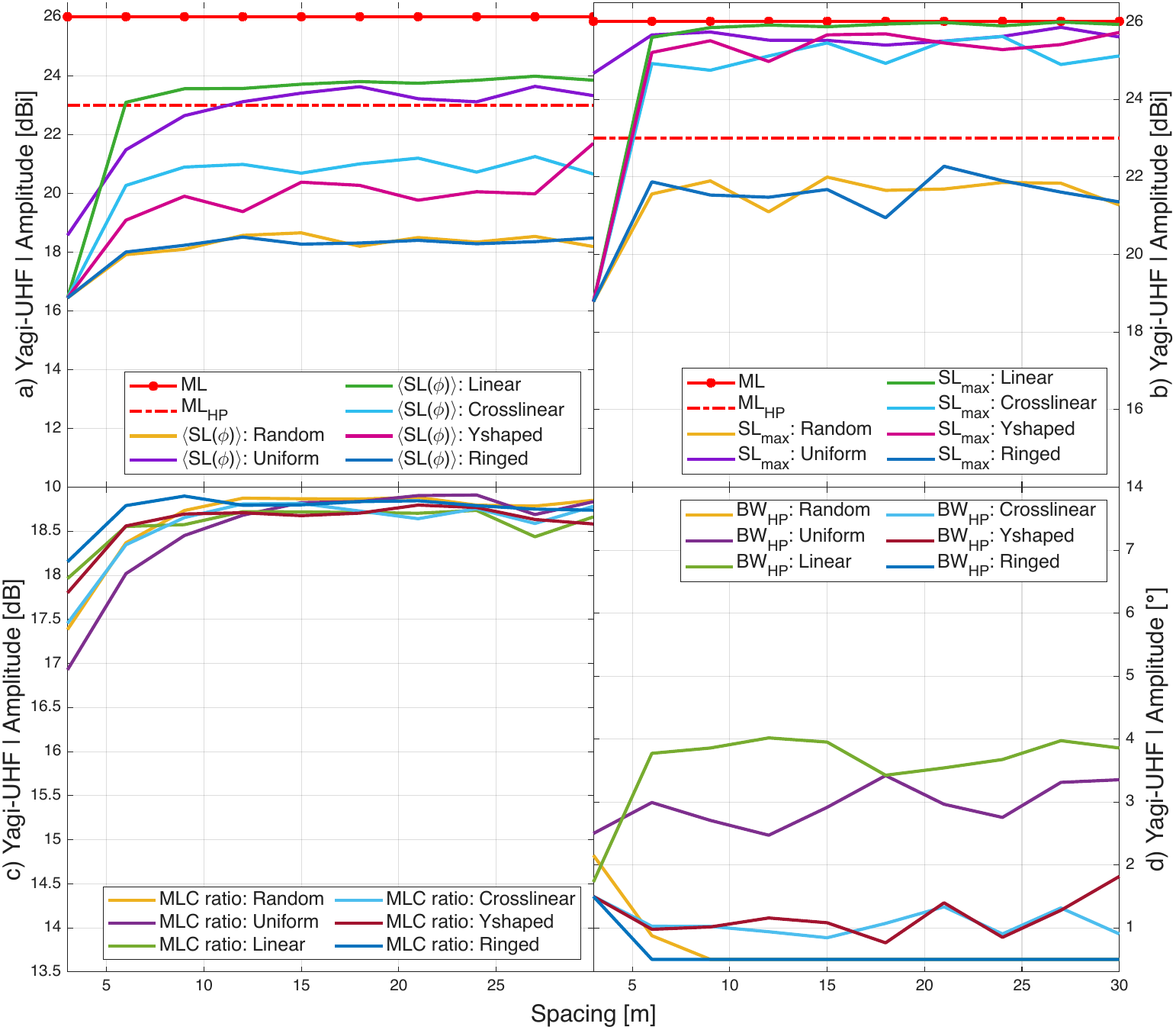}
    \caption{\textbf{Array density analysis} | Yagi-UHF phased array catalog: a) $\mathbf{\langle SL(\phi) \rangle}$, b) $\mathbf{SL(\phi_0)_{max}}$, c) $\mathbf{MLC}$ ratio, and d) $\mathbf{BW_{HP}}$.}
    \label{ABRA_YagiUHF}
\end{figure}

\textbf{A. $\langle SL(\phi) \rangle$ Analysis}
Fig.~\ref{ABRA_YagiUHF}a shows the $\mathbf{ML}$, $\mathbf{ML_{HP}}$, and $\mathbf{\langle SL(\phi) \rangle}$ behavior for a Yagi-UHF phased array catalog. Smaller spacings decrease $\mathbf{\langle SL(\phi) \rangle}$, whereas larger spacings increase $\mathbf{\langle SL(\phi) \rangle}$. nonstructured arrays had the lowest $\mathbf{\langle SL(\phi) \rangle}$. Y-shaped and cross-linear arrays had moderate $\mathbf{\langle SL(\phi) \rangle}$. Uniform and linear arrays had the highest $\mathbf{\langle SL(\phi) \rangle}$. 

\begin{figure}[b!]
    \centering
    \includegraphics[width=\columnwidth,clip=true]{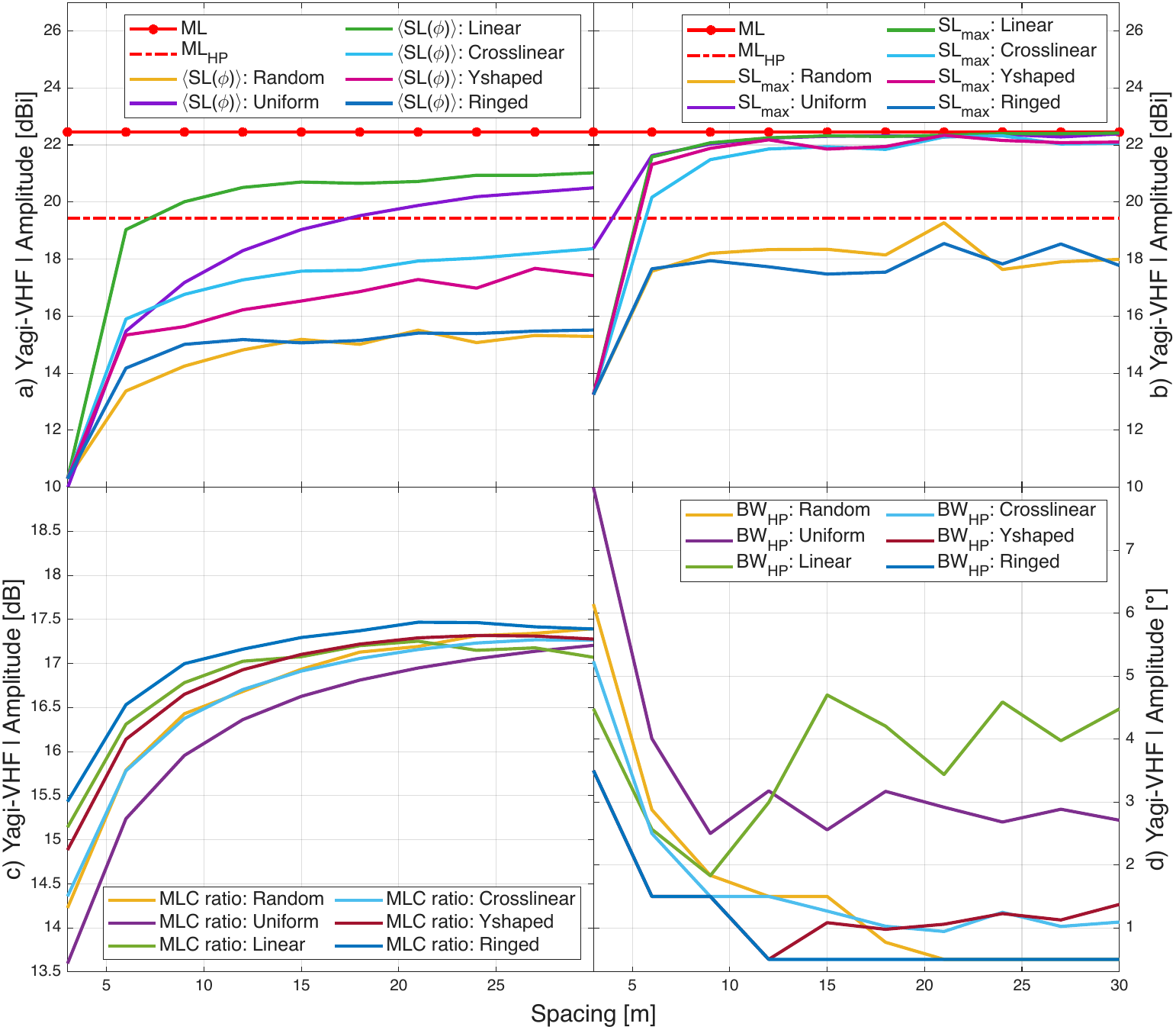}
    \caption{\textbf{Array density analysis} | Yagi-VHF phased array catalog: a) $\mathbf{\langle SL(\phi) \rangle}$, b) $\mathbf{SL(\phi_0)_{max}}$, c) $\mathbf{MLC}$ ratio, and d) $\mathbf{BW_{HP}}$.}
    \label{ABRA_YagiVHF}
\end{figure}

Fig.~\ref{ABRA_YagiVHF}a shows the $\mathbf{ML}$, $\mathbf{ML_{HP}}$, and $\mathbf{\langle SL(\phi) \rangle}$ behavior for a Yagi-VHF phased array catalog. Smaller spacings decrease $\mathbf{\langle SL(\phi) \rangle}$, whereas larger spacings increase $\mathbf{\langle SL(\phi) \rangle}$. nonstructured arrays had the lowest $\mathbf{\langle SL(\phi) \rangle}$. Y-shaped and cross-linear arrays had moderate $\mathbf{\langle SL(\phi) \rangle}$. Uniform and linear arrays had the highest $\mathbf{\langle SL(\phi) \rangle}$.

\textbf{B. $\mathbf{SL(\phi_0)_{max}}$ Analysis}
Fig.~\ref{ABRA_YagiUHF}b shows the $\mathbf{ML}$, and $\mathbf{SL(\phi_0)_{max}}$ behavior for a Yagi-UHF array catalog. nonstructured sets had the lowest $\mathbf{SL(\phi_0)_{max}}$, whereas structured sets had the highest. 

Fig.~\ref{ABRA_YagiVHF}b shows the $\mathbf{ML}$, and $\mathbf{SL(\phi_0)_{max}}$ behavior for a Yagi-VHF array catalog. nonstructured sets had the lowest $\mathbf{SL(\phi_0)_{max}}$, whereas structured sets showed the highest.

\textbf{C. $\mathbf{MLC}$ ratio Analysis}
Fig.~\ref{ABRA_YagiUHF}c shows the $\mathbf{MLC}$ ratio trend for a Yagi-UHF array catalog. All layouts had a similar increasing trend for $\mathbf{MLC}$ ratio throughout the sweep, with ringed arrays slightly outperforming others and uniform arrays underperforming other layouts at small spacings. The sweep's start has a $48$--$60\times$ $\mathbf{ML}$ -to-$\mathbf{\langle BP \rangle}$ multiplier. The sweep's end has a $70$--$76\times$ $\mathbf{ML}$-$\mathbf{\langle BP \rangle}$ multiplier.
Fig.~\ref{ABRA_YagiVHF}c shows the $\mathbf{MLC}$ ratio behavior for a Yagi-VHF array catalog. All layouts had a similar increasing trend for $\mathbf{MLC}$ ratio throughout the sweep, with ringed arrays outperforming and uniform arrays underperforming other layouts across all spacings. The sweep's start has a $22$--$34\times$ $\mathbf{ML}$-$\mathbf{\langle BP \rangle}$ multiplier. The sweep's end has a $50$--$53\times$ $\mathbf{ML}$-$\mathbf{\langle BP \rangle}$ multiplier.

\textbf{D. $\mathbf{BW_{HP}}$ Analysis}
Fig.~\ref{ABRA_YagiUHF}d shows the $\mathbf{BW_{HP}}$ behavior for a Yagi-UHF array catalog. nonstructured arrays had the smallest $\mathbf{BW_{HP}}$: for most spacings, it was below the resolution of our angular sampling. However, structured arrays had a much larger $\mathbf{BW_{HP}}$, especially uniform and linear arrays.  The $\mathbf{BW_{HP}}$ was mostly constant across the element separation sweep.
Fig.~\ref{ABRA_YagiVHF}d shows the $\mathbf{BW_{HP}}$ trend for a Yagi-VHF array catalog. nonstructured arrays had the smallest $\mathbf{BW_{HP}}$, again dropping below our angular resolution for larger element separations. Structured arrays had a larger $\mathbf{BW_{HP}}$. Arrays showed decreasing $\mathbf{BW_{HP}}$ with increasing spacing.

\section{Conclusion}
The general $\mathbf{ SL(\phi)}$ results indicated that Yagi-UHF/VHF random arrays are suitable for satellite communications due to high H($\phi$)-plane attenuation.

The element sweep results indicate that the Yagi-UHF/VHF random arrays had the lowest $\mathbf{\langle SL(\phi) \rangle}$, the lowest $\mathbf{SL_{max}}$, the highest $\mathbf{MLC}$ ratio, and the lowest $\mathbf{BW_{HP}}$.

The E($\theta$)-plane electronic steering analysis indicated that the uniform Yagi-UHF/VHF array had the lowest $\mathbf{\langle SL \rangle}$. The random Yagi-UHF/VHF arrays show the highest $\mathbf{\Delta\theta}$ whether considering $\mathbf{\langle SL \rangle}$, $\mathbf{SL_{max}}$ or $\mathbf{MLC}$ ratio. The random Yagi-UHF array had the lowest $\mathbf{SL_{max}}$, whereas the linear Yagi-VHF array had the lowest $\mathbf{SL_{max}}$. All Yagi-UHF/VHF arrays show little $\mathbf{MLC}$ ratio  variation. The ringed Yagi-UHF/VHF array had the lowest $\mathbf{BW_{HP}}$. 
The electro-mechanical E($\theta$)-plane steering analysis indicated that the uniform Yagi-UHF/VHF array had the lowest $\mathbf{\langle SL \rangle}$. The random Yagi-UHF/VHF arrays had the lowest $\mathbf{SL_{max}}$. All Yagi-UHF/VHF arrays show little $\mathbf{MLC}$ ratio variance. The ringed Yagi-UHF/VHF array had the lowest $\mathbf{BW_{HP}}$.

The array density analysis indicated that the random Yagi-UHF/VHF arrays had the lowest $\mathbf{\langle SL \rangle}$, the lowest $\mathbf{SL_{max}}$, the highest $\mathbf{MLC}$ ratio, and the lowest $\mathbf{BW_{HP}}$.

With the knowledge between this paper and our previous work~\cite{11533406}, we concluded that whereas it is better to had low spacings for $\mathbf{SL(\phi)}$ mitigation, we also had to monitor inter-element spectra cross-talk when dealing with smaller spacings. Fortunately, at 3\,m spacing (($4.35\lambda_{UHF}$ and $1.45\lambda_{VHF}$)) chosen for mechanical rotor purposes, we observed no inter-element spectra cross-talk, and $\mathbf{SL(\phi)}$ reduction is excellent for random arrays.

For future work, we plan to perform this systematic radiative and spectral analysis for a Patch-X phased array catalog. We also plan to perform a radiative analysis for a Patch-X phased subarrayed catalog (sparse arrays whose individual "elements" are themselves denser patch antenna sub-arrays).

In summary, random-type layouts offer better performance than structured layouts for most metrics and analyses in the radiative domain.

\section*{Acknowledgment}

We thank the South Texas Space Science Institute and the University of Texas Rio Grande Valley for the resources that made the advancement of this research project.

\bibliographystyle{IEEEtran}
\bibliography{reference}

@book{balanis,
  author    = {C. A. Balanis},
  title     = {Antenna Theory: Analysis and Design},
  edition   = {3},
  publisher = {Wiley},
  address   = {New York, NY, USA},
  year      = {2005}
}

@book{mailloux2005,
  author    = {R. J. Mailloux},
  title     = {Phased Array Antenna Handbook},
  edition   = {2},
  publisher = {Artech House},
  address   = {Boston, MA, USA},
  year      = {2005}
}

@online{antennaTheory,
  author = {{Antenna-Theory.com}},
  title  = {Radiation pattern definitions},
  year   = {2024},
  url    = {https://www.antenna-theory.com/basics/radPatDefs.php},
  note   = {Accessed: Oct. 28, 2024}
}

@book{johnson1993,
  author    = {D. H. Johnson and D. E. Dudgeon},
  title     = {Array Signal Processing: Concepts and Techniques},
  publisher = {Prentice Hall},
  address   = {Upper Saddle River, NJ, USA},
  year      = {1993}
}

@inproceedings{9515267,
  author    = {M. Q. Alolyania and K. M. Harb},
  title     = {Phased array antennas for satellite communications},
  booktitle = {Proc. IEEE 12th Control and System Graduate Research Colloquium (ICSGRC)},
  year      = {2021},
  pages     = {150--153},
  doi       = {10.1109/ICSGRC53186.2021.9515267}
}

@article{chen2022,
  author  = {Z. N. Chen and Q. Xianming and X. Tang and W. Liu and R. Xu},
  title   = {Phased array metantennas for satellite communications},
  journal = {IEEE Communications Magazine},
  volume  = {60},
  pages   = {46--50},
  year    = {2022},
  doi     = {10.1109/MCOM.001.2100538}
}

@INPROCEEDINGS{6238181,
  author={Zhang, Jian and Yang, Xue-Song and Li, Jia-Lin and Wang, Bing-Zhong},
  booktitle={The 2012 International Workshop on Microwave and Millimeter Wave Circuits and System Technology}, 
  title={A linear phased array with reconfigurable dynamic Yagi-Uda patch antenna elements}, 
  year={2012},
  volume={},
  number={},
  pages={1-4},
  doi={10.1109/MMWCST.2012.6238181}}

@INPROCEEDINGS{10867556,
  author={Saharani, Aulia and Hendrantoro, Gamantyo and Kuswidiastuti, Devy and Akbar, Fannush S. and Firdausi, Ahmad},
  booktitle={2024 IEEE Asia-Pacific Microwave Conference (APMC)}, 
  title={Design of Planar Arrays with Cross-line Franklin Arrays as Elements for Vehicular Radars}, 
  year={2024},
  volume={},
  number={},
  pages={1180-1182},
  doi={10.1109/APMC60911.2024.10867556}}

@article{WU2024100276,
title = {Sparse antenna array design methodologies: A review},
journal = {Journal of Electronic Science and Technology},
volume = {22},
number = {3},
pages = {100276},
year = {2024},
issn = {1674-862X},
doi = {https://doi.org/10.1016/j.jnlest.2024.100276},
url = {https://www.sciencedirect.com/science/article/pii/S1674862X24000442},
author = {Pan Wu and Yan-Hui Liu and Zhi-Qin Zhao and Qing-Huo Liu}
}

@Article{s25123714,
AUTHOR = {Ahmed, Fayyadh H. and Khamas, Salam K.},
TITLE = {Large- and Small-Scale Beam-Steering Phased Array Antennas Using Variable Phase BLC for Millimeter-Wave Applications},
JOURNAL = {Sensors},
VOLUME = {25},
YEAR = {2025},
NUMBER = {12},
ARTICLE-NUMBER = {3714},
URL = {https://www.mdpi.com/1424-8220/25/12/3714},
PubMedID = {40573598},
ISSN = {1424-8220},
DOI = {10.3390/s25123714}
}

@INPROCEEDINGS{10238083,
  author={Saha, Nabanita and Mahbub, Ifana},
  booktitle={2023 IEEE International Symposium on Antennas and Propagation and USNC-URSI Radio Science Meeting (USNC-URSI)}, 
  title={Modeling and Optimization of the Steering Range of a Phased Array Antenna for Neuromodulation Applications in the Near-Field Region}, 
  year={2023},
  volume={},
  number={},
  pages={1387-1388},
  doi={10.1109/USNC-URSI52151.2023.10238083}}

@ARTICLE{10850628,
  author={Wan, Yinglu and Liao, Shaowei and Wang, Yuqi and Li, Liangying and Wei, Jia and Che, Wenquan and Xue, Quan},
  journal={IEEE Transactions on Antennas and Propagation}, 
  title={From Curved to Planar: Enabling Large-Spacing Phased Array Antenna to Achieve Grating- Lobe-Free Wide-Angle Scanning}, 
  year={2025},
  volume={73},
  number={5},
  pages={2990-3003},
  doi={10.1109/TAP.2025.3529772}}

@misc{LuisBres,
  author       = {Bres, Luis M.},
  title        = {Phased Array Analysis},
  year         = {2026},
  url = {https://github.com/luisbres95/Phased\_Array\_Analysis},
  note         = {GitHub repository}
}

@manual{mathworks_pattern_function,
  author       = {MathWorks},
  title        = {pattern - Plot Radiation Pattern of Antenna, Array, or Embedded Element of Array},
  organization = {MathWorks},
  year         = {2026},
  url          = {https://www.mathworks.com/help/antenna/ref/cavity.pattern.html},
  note         = {MATLAB Antenna Toolbox documentation. Accessed: 2026-05-03}
}

@ARTICLE{11533406,
  author={Bres, Luis M. and Hernandez, Luis A. and Creighton, Teviet D.},
  journal={IEEE Access}, 
  title={Frequency and Radiative Analysis of Random Yagi-UHF/VHF Phased Array}, 
  year={2026},
  volume={14},
  number={},
  pages={94137-94147},
  doi={10.1109/ACCESS.2026.3695535}}

@INPROCEEDINGS{LOFASM3,
       author = {{Dartez}, Louis and {Creighton}, Teviet and {Jenet}, Fredrick and {Dolch}, Timothy and {Boehler}, Keith and {Bres}, Luis and {Cole}, Brent and {Luo}, Jing and {Miller}, Rossina and {Murray}, James and {Reyes}, Alex and {Rivera}, Jesse},
        title = "{Current Status of The Low Frequency All Sky Monitor}",
    booktitle = {American Astronomical Society Meeting Abstracts \#231},
         year = 2018,
       series = {American Astronomical Society Meeting Abstracts},
       volume = {231},
        month = jan,
          eid = {442.01},
        pages = {442.01},
       adsurl = {https://ui.adsabs.harvard.edu/abs/2018AAS...23144201D}
}

@misc{cst2024,
  author = {{Dassault Syst{\`e}mes}},
  title = {{CST Studio Suite}},
  year = {2019},
  note = {Version 2019},
  url = {https://www.3ds.com/products/simulia/cst-studio-suite},
}

\vskip 0pt plus -1fil

\begin{IEEEbiography}[{\includegraphics[width=1in,height=1.25in,clip,keepaspectratio]{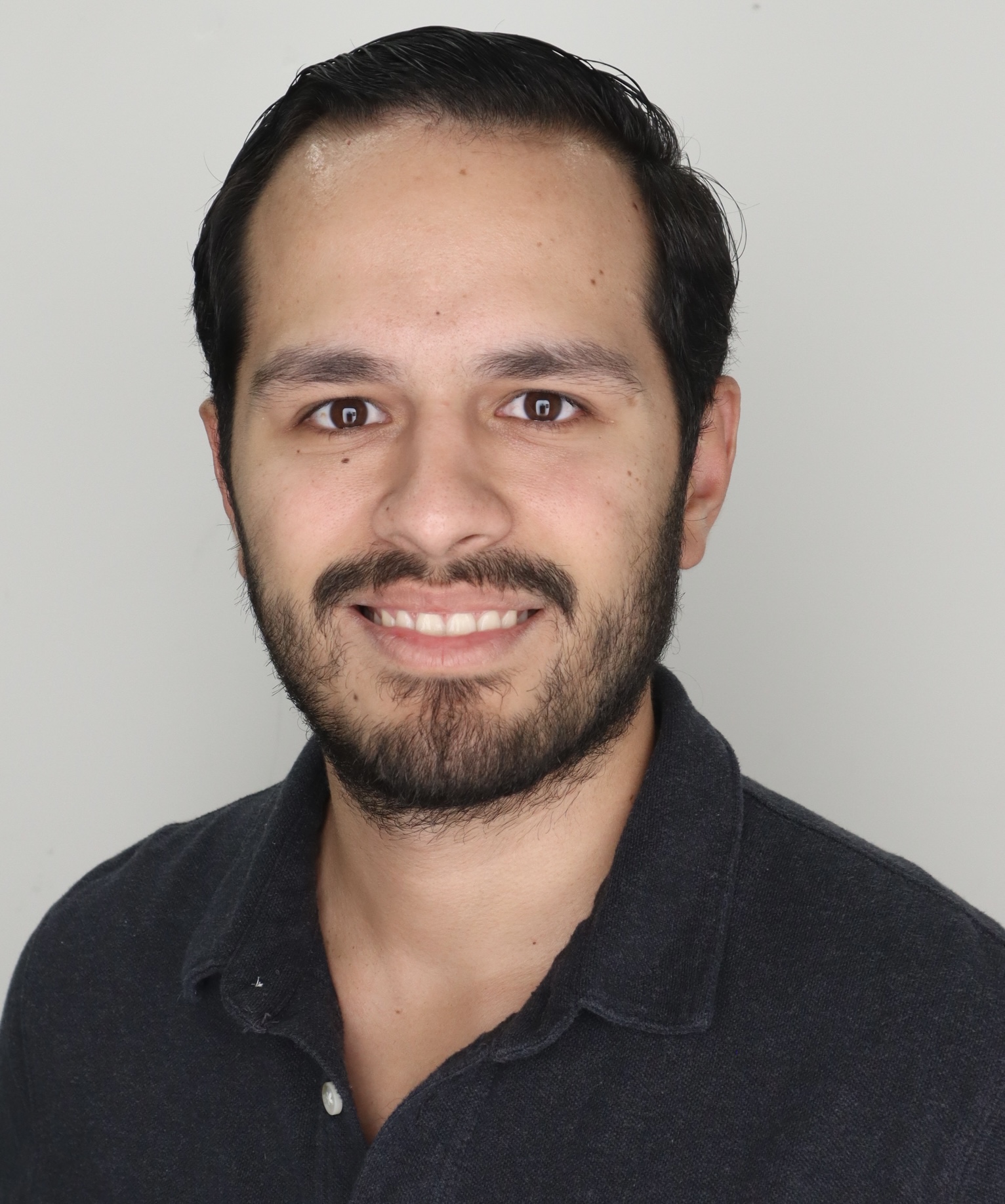}}]{Luis M. Bres} received his Ph.D.. in physics in 2026 at the University of Texas Rio Grande Valley (UTRGV), his M.S. in physics in 2021 at UTRGV, and his B.S. in physics in 2018 at UTRGV.
From 2016-2018 he was an undergraduate research assistant at the Center for Advanced Radio Astronomy (CARA) at UTRGV. From 2019-2021 he was a graduate research assistant at CARA at UTRGV. From 2022-2026 he was a Ph.D.. research assistant at CARA at UTRGV. His research interests include phased array analysis, antenna analysis, and systematic evaluation of phased arrays with different array layouts.
\end{IEEEbiography}

\vskip 0pt plus -1fil

\begin{IEEEbiography}[{\includegraphics[width=1in,height=1.25in,clip,keepaspectratio]{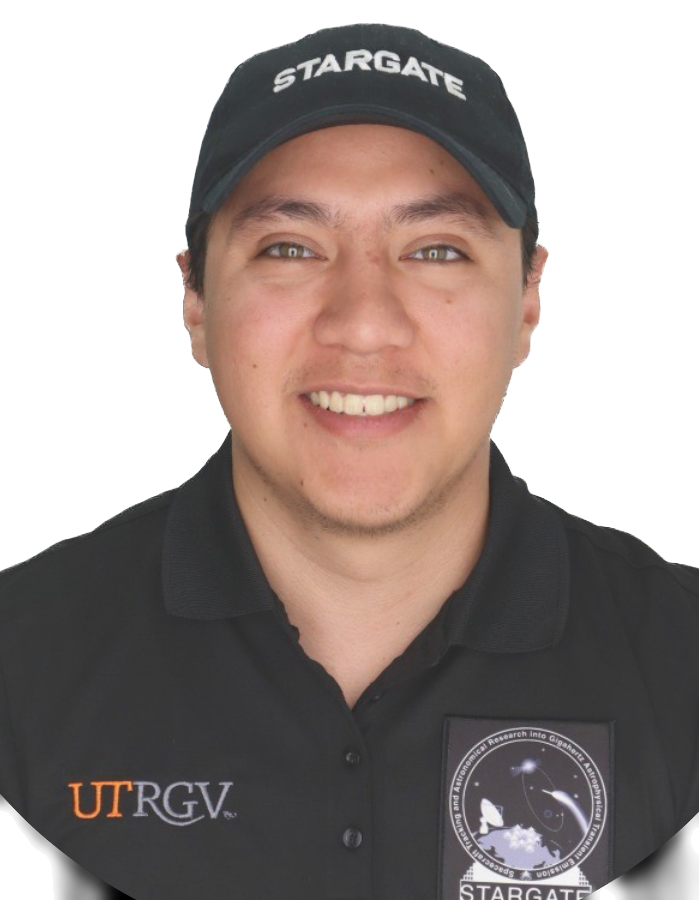}}]{Luis. A., Hernandez} 
received his B.S. degree in mechatronics in 2019 from Tecnologico Nacional de Mexico de Nuevo Laredo and his M.S. in Electrical Engineering in 2023 at UTRGV. Currently, he is pursuing his Ph.D. in Physics at UTRGV. From 2019 to 2022, he was a graduate research assistant on the Blue Energy Project under the guidance of Dr. Yang. From 2022 to date, he is a Ph.D. research assistant at CARA at UTRGV. His research interests are reconfigurable patch antennas, metamaterials analysis, and phased array system architecture. 
\end{IEEEbiography}

\vskip 0pt plus -1fil

\begin{IEEEbiography}[{\includegraphics[width=1in,height=1.25in,clip,keepaspectratio]{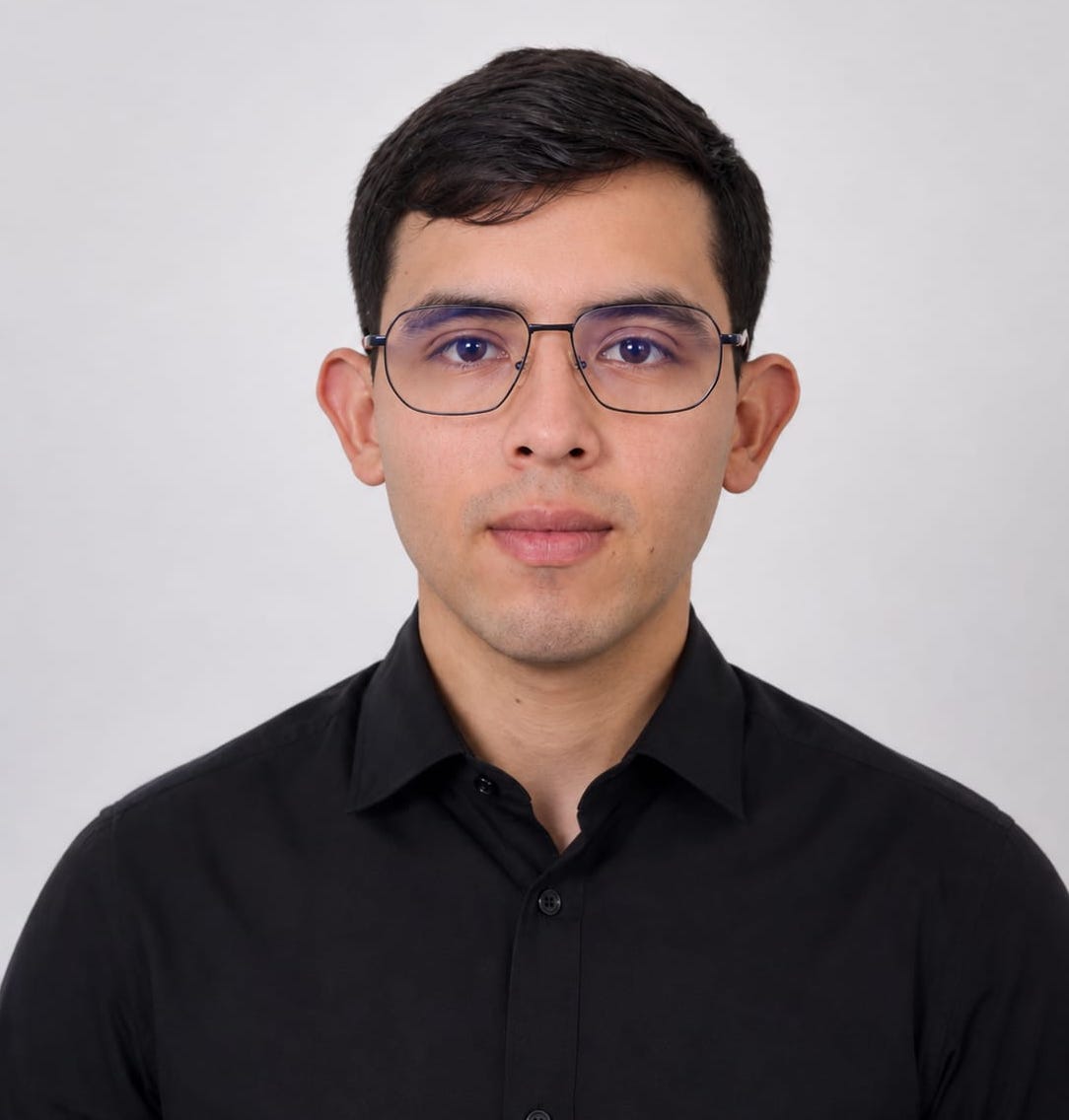}}]{Ricardo, Ledezma} 
is currently pursuing an MSIS in Physics at The University of Texas Rio Grande Valley (UTRGV). He received his bachelor's degree in Computer Systems Engineering from Tecnológico Nacional de México (TecNM), Campus Matamoros. His current research focuses on phased-array antenna systems, digital signal processing, and GPU-accelerated computing. His research interests include high-performance computing and GPU and FPGA signal processing.
\end{IEEEbiography}

\vskip 0pt plus -1fil

\begin{IEEEbiography}[{\includegraphics[width=1in,height=1.25in,clip,keepaspectratio]{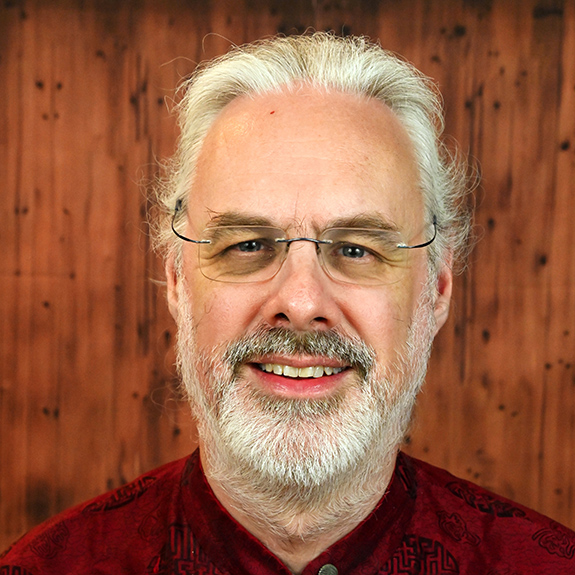}}]{Teviet D. Creighton} received his B.S. degree in physics from the University of Calgary in 1995 and his Ph.D. degree in physics from the California Institute of Technology in 2000.

Since 2021, he has been a Professor at UTRGV, where he was promoted from Associate Professor (2015-2021). He is a prolific author of more than 240 articles. His research interests include gravitational wave astrophysics, developing techniques for detecting gravitational waves from compact binaries (neutron stars and black holes), and pulsar timing array studies.

\end{IEEEbiography}
\EOD

\end{document}